\documentclass[10pt,aps,prl,twocolumn,superscriptaddress,amsmath,amssymb,floatfix]{revtex4-2}
\usepackage{graphicx}
\usepackage{bm}
\usepackage{microtype}
\usepackage[hidelinks,pdftitle={A generalized Abbe theorem for optical resolution},pdfauthor={Hu Cang and Yuan Wang},pdfcreator={},pdfproducer={}]{hyperref}
\newcommand{\F}{\mathcal{F}}

\begin{document}

\title{A generalized Abbe theorem for optical resolution}

\author{Hu Cang}
\email{cangh@uci.edu}
\affiliation{University of California, Irvine, Irvine, CA 92697, USA}

\author{Yuan Wang}
\affiliation{The University of Hong Kong, Pokfulam Road, Hong Kong, China}

\begin{abstract}
For 150 years, Abbe's limit, $\Delta x=\lambda_0/(2n\sin\alpha)$, has rested on a binary cutoff: propagating waves form the image, while near-field waves never reach the detector. Nanoscopy lenses carry near-field waves to the far field and replace this cutoff with gradual optical absorption. Here we derive a generalized Abbe theorem in Shannon form that limits the resolution of such lenses. Treating each spatial pattern as a noisy channel, we call a detail resolved once at least one bit reaches the detector. From a rotated complex-power theorem, we prove that passive materials slow near-field decay by at most a loss-governed factor $G$, rising from 1 in free space to over 100 in low-loss crystals. For a non-resonant magnifier, this yields $N\ln[\lambda_0/(2n\Delta x)]\lesssim G\ln S$ across $N=\ell/\Delta x$ points in a field of view $\ell$ at per-channel signal-to-noise ratio $S$. The law recovers Abbe's limit for wide fields, whereas in narrow fields $\ell$ replaces the wavelength and $G$ replaces the refractive index, turning resolution targets into quantitative loss budgets for nano-optics.
\end{abstract}

\maketitle

For 150 years, Abbe's diffraction limit $\Delta x=\lambda_0/(2n\sin\alpha)$ has anchored optical imaging and lithography~\cite{Abbe1873,BornWolf}, with $\lambda_0$ the vacuum wavelength, $n$ the refractive index and $\alpha$ the aperture half-angle. It rests on a binary cutoff. Spatial frequencies below $2\pi n/\lambda_0$ form the passband and propagate to the detector, while those above decay within a wavelength and never arrive. Because the cutoff is abrupt, Abbe's limit ignores the signal-to-noise ratio and the image size~\cite{ToraldoDiFrancia1955,Kosarev1990,BerteroDeMol1996}.

To recover these cut-off waves for nanoscopy, three routes are commonly used. Relay keeps the transverse wavenumber, as in probes and planar superlenses~\cite{Synge1928,Pendry2000,Fang2005}. Magnification keeps the angular order and expands the waves until they propagate, as in hyperlenses and related magnifiers~\cite{Jacob2006,SalandrinoEngheta2006,Liu2007,Smolyaninov2007,Stockman2004,Cang2015}. Scattering mixes spatial frequencies, as in far-field superlenses~\cite{LiuFSL2007}. In each route, absorption dims fine detail gradually~\cite{Smith2003,Podolskiy2005,Cang2015}, so Abbe's binary cutoff no longer applies to these nanoscopy lenses. Resolution then depends on the signal, the image size and the material.

\begin{figure*}[t]
\includegraphics[width=\textwidth]{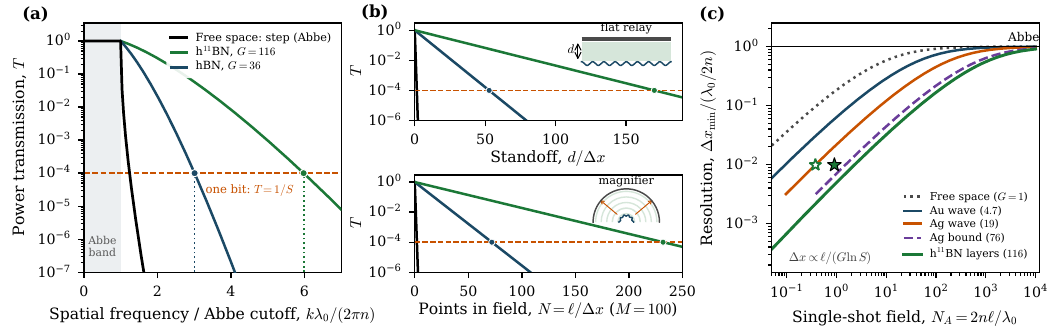}
\caption{\textbf{The Shannon form of Abbe's theorem.} (a) Power transmission versus spatial frequency. Free space (black, evanescent decay over one wavelength) forms a step. The magnifier bound $T_0^{1/G}$ ($C=1$, circumference $50\,\lambda_0/n$, each channel magnified until it radiates) decays smoothly, moving its one-bit crossing $T=1/S$ (circles, $S=10^4$) to $3.0\times$ (hBN, $G=36$) and $6.0\times$ (h$^{11}$BN, $G=116$) Abbe's cutoff. (b) Eq.~\eqref{eq:main} for a flat relay across standoff $d$ (top) and a $100\times$ magnifier carrying $N$ points from circumference $\ell$ (bottom); colors as in (a). (c) Resolution limit [Eq.~\eqref{eq:W}] versus single-shot field $N_A=2n\ell/\lambda_0$ ($S=10^4$), using bulk $G$ from Table~\ref{tab:materials} (``wave'': $G_{\rm wave}$; ``layers''/``bound'': $G_{\rm mat}$); curves stop at the 1-nm continuum limit for air output ($n=1$). Stars: full-wave h$^{11}$BN lens (Sec.~S11 of Ref.~\cite{SM}) into ZnSe (13.7~nm, filled) and air (33~nm, open), limited by outer radius.}
\label{fig:cap}
\end{figure*}

Here we derive a generalized Abbe theorem in Shannon form and test it against exact solutions~\cite{SM}. Figure~\ref{fig:cap} previews the result. In free space, transmission drops from 1 to below the noise floor at the cutoff, so a detail either passes or is lost [Fig.~\ref{fig:cap}(a), black]. In a nanoscopy lens it falls smoothly and crosses the noise floor beyond the cutoff (circles). The material sets how far a near-field wave can travel before it fades [Fig.~\ref{fig:cap}(b)]. The field of view is the size of the image taken in one shot, and it sets how far the wave must travel. Together they determine the optical resolution. A small field of view can therefore resolve detail far below Abbe's limit, whereas a large one returns to it [Fig.~\ref{fig:cap}(c)].

\textit{One bit per detail.}---To make this picture quantitative, we treat a nanoscopy lens as an information channel from object to detector~\cite{Shannon1949}. Each spatial pattern forms a channel that, for coherent detection with additive Gaussian noise, carries $\log_2(1+ST)$ bits at power transmission $T$. Here $S$ is the per-channel signal-to-noise ratio at the input before loss. We call a channel resolved when at least one bit reaches the detector, $T\ge1/S$~\cite{ToraldoDiFrancia1955,CoxSheppard1986}. In free space this rule stops at Abbe's cutoff. In a nanoscopy lens, near fields attenuate gradually, so resolution depends on how slowly the material lets a fine pattern decay.

\textit{Materials slow near-field decay up to $G$-fold.}---Most of the energy of a near-field pattern is reactive and stays bound to the pattern. As the pattern travels through a nanoscopy lens, the lens material dissipates part of this bound energy. The ratio of stored to dissipated energy limits how slowly the pattern can decay. This ratio sets the figure of merit $G$, which acts as a quality factor of the material. We compute $G$ with a rotated complex power.

Consider a quasi-static near field $\bm{E}=-\nabla\Phi$, with $\nabla\cdot(\epsilon\nabla\Phi)=0$, in a medium of permittivity $\epsilon$ (${\rm Im}\,\epsilon\ge0$). Its complex power flux $\Phi^*\epsilon\nabla\Phi$ carries active power in the imaginary part and reactive power in the real part (for $e^{-i\omega t}$). Rotating this flux by a constant angle $\tau$~\cite{CherkaevGibiansky1994,Milton2002} gives a twisted flux $\bm{J}_\tau={\rm Im}(e^{-i\tau}\Phi^*\epsilon\nabla\Phi)$, which obeys a local law:
\begin{equation}
\nabla\cdot\bm{J}_\tau=-|\epsilon|\sin(\tau-\arg\epsilon)\,|\nabla\Phi|^2 .
\label{eq:local}
\end{equation}
The normal component of $\bm{J}_\tau$ is continuous across interfaces, so interfaces add no source term.

\begin{figure}[t]
\includegraphics[width=\columnwidth]{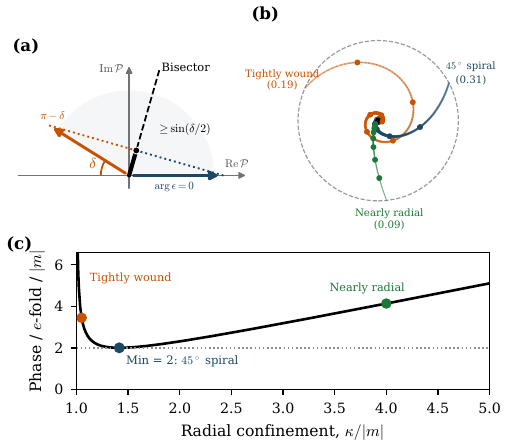}
\caption{\textbf{Energetic origin and the logarithmic-spiral optimum.} (a) Per $e$-fold of radius, the complex power flux $\mathcal{P}$ through a circle advances along $\arg\epsilon$ by $|\epsilon||\nabla\Phi|^2$. Dielectrics ($0$) and absorbing media ($\pi-\delta$) both advance along the bisector by at least $\sin(\delta/2)$ of their length, which gives $G_{\rm mat}=1/\sin(\delta/2)$. The shaded region marks the allowed sector $0\le\arg\epsilon\le\pi-\delta$. (b) Single-guided-wave ray trajectories (angular order $m=2$, magnification $M=20$, quality factor $Q=10$, dimensionless wavenumber $\kappa=|k|r$) for tightly wound ($\kappa=1.05|m|$), $45^\circ$ spiral ($\kappa=\sqrt{2}|m|$) and nearly radial ($\kappa=4|m|$) confinement. Dots mark $\pi$ phase steps, numbers give the surviving amplitude, and the dashed circle marks the outer radius. (c) Normalized phase per $e$-fold reaches its minimum of $2$ on the $45^\circ$ spiral.}
\label{fig:concept}
\end{figure}

We apply this law to a composite of lossless dielectrics (permittivity $\epsilon_d>0$) and one absorbing constituent of negative permittivity $\epsilon_m=\epsilon_m'+i\epsilon_m''=|\epsilon_m|e^{i(\pi-\delta)}$, such as a metal or a polar crystal. Its loss angle is $\delta\simeq\epsilon_m''/|\epsilon_m'|$. All permittivities then lie in the sector $0\le\arg\epsilon\le\pi-\delta$. We choose $\tau=\pi-\delta/2$, at right angles to the bisector of this sector. Along the path of a pattern, the complex power through each cross-section grows by $|\epsilon||\nabla\Phi|^2$ in the direction $\arg\epsilon$ of the complex plane, which is $0$ in the dielectrics and $\pi-\delta$ in the absorber [Fig.~\ref{fig:concept}(a)]. With this $\tau$, $-{\rm Im}(e^{-i\tau}\epsilon)$ is the projection of $\epsilon$ onto the bisector. This projection is at least $\sin(\delta/2)|\epsilon|$ for both directions. Equation~\eqref{eq:local} then gives $\nabla\cdot\bm{J}_\tau\le-|\epsilon||\nabla\Phi|^2/G_{\rm mat}$ in every material, with
\begin{equation}
G_{\rm mat}=\frac{1}{\sin(\delta/2)}\simeq\frac{2|\epsilon_m'|}{\epsilon_m''} .
\label{eq:gmat}
\end{equation}
The twisted flux therefore leaks everywhere, at a rate set by the loss angle alone.

\begin{figure}[t]
\includegraphics[width=\columnwidth]{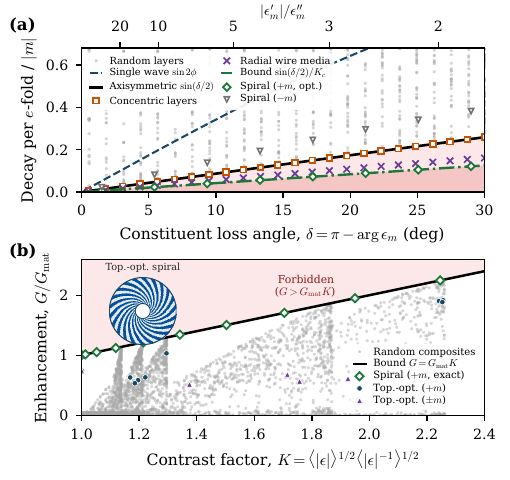}
\caption{\textbf{Material and microstructure bounds.} (a) Decay per $e$-fold per $|m|$ ($1/G$) versus loss angle $\delta$ (top: $|\epsilon_m'|/\epsilon_m''$): concentric layers (squares) on $\sin(\delta/2)$ (black), random stacks (grey), single waves ($\sin2\phi$, $\tan\phi=1/Q$, dashed), and for $|\epsilon_m|=15$ with air, radial wires (crosses) and spirals ($+m$ diamonds, $-m$ triangles) against $\sin(\delta/2)/K_c$ (dash-dotted); light/dark shading marks axisymmetric/microstructure forbidden zones. (b) $G/G_{\rm mat}$ versus $K=\sqrt{\langle|\epsilon|\rangle\langle|\epsilon|^{-1}\rangle}$: spirals (diamonds) on $G=G_{\rm mat}K$, random laminates (grey), and pixel-optimized cells for $+m$ (circles; inset) or $\pm m$ (triangles).}
\label{fig:universal}
\end{figure}

Finer patterns leak faster. Let $s$ run along the path of a conserved transverse harmonic of wavenumber $k_t$. On each cross-section, $|\nabla\Phi|^2=|\partial_s\Phi|^2+k_t^2|\Phi|^2\ge2k_t|\Phi||\partial_s\Phi|\ge2k_t|J_{\tau,s}|/|\epsilon|$. Integrating Eq.~\eqref{eq:local} over a plane or cylindrical cross-section cancels transverse divergence, so the section flux $\F_\tau=\int J_{\tau,s}\,dA$ obeys $d\F_\tau/ds\le-(2k_t/G_{\rm mat})|\F_\tau|$. Integrating along $s$, we obtain our central result (Secs.~S2--S5 of Ref.~\cite{SM}):
\begin{equation}
T\ \le\ C\,T_0^{1/G},\qquad T_0=\exp\Big(-2\!\int k_t\,ds\Big).
\label{eq:main}
\end{equation}
Here $T_0$ is the free-space transmission of the same pattern along the same path, and $G$ is the largest factor by which a structure slows decay relative to vacuum. Vacuum gives $G=1$ ($\tau=\pi/2$), and planar or axisymmetric composites obey $G\le G_{\rm mat}$, with equality for matched layers [Fig.~\ref{fig:universal}(a)]. The familiar figure of merit $|\epsilon_m'|/\epsilon_m''$~\cite{WangShen2006} thus becomes an exact ceiling, $G_{\rm mat}\simeq2|\epsilon_m'|/\epsilon_m''$, while microstructure and anisotropy can raise $G$ further below. The path enters only through $T_0$, and the material and structure only through $G$.

The end factor $C$ depends only on the input and output regions. For non-resonant propagating ends (with $S$ referred to incident power), $C$ lies between 1 and 2~\cite{SM}. Surface resonances can amplify near fields by orders of magnitude~\cite{Pendry2000}; they enter only through $C$ (adding at most $\ln C$ to $\ln S$, up to ${\sim}2\ln G$ in our tests; Sec.~S5) and leave the decay rate unchanged. Equation~\eqref{eq:main} is the near-field counterpart of the Wheeler--Chu limit~\cite{Wheeler1947,Chu1948,KuangMiller2020,Gustafsson2020}: stored reactive energy limits a small antenna's bandwidth, and here limits how far a fine pattern travels through an absorbing medium.

Equation~\eqref{eq:main} holds channel by channel for relay and magnification; scattering obeys it collectively (Theorem~5, Sec.~S3 of Ref.~\cite{SM}). A flat relay across a distance $d$ has $T_0=e^{-2|k_x|d}$ for transverse wavenumber $k_x$. A radial magnifier expands from radius $r_{\rm in}$ to $r_{\rm out}=Mr_{\rm in}$, so angular harmonic $e^{im\theta}$ ($k_t=|m|/r$) has $T_0=M^{-2|m|}$. For the magnifier of Fig.~\ref{fig:cap}(a), the one-bit point moves to 3.0 times Abbe's cutoff for natural hexagonal boron nitride (hBN, $G=36$) and 6.0 times for isotopically purified h$^{11}$BN ($G=116$) (circles). Figure~\ref{fig:cap}(b) plots Eq.~\eqref{eq:main} for both routes. In free space (black), a period $2\Delta x$ falls below one bit within a standoff of $1.5\Delta x$ in a relay, and a $100\times$ magnifier carries only two points ($N=\ell/\Delta x$ on circumference $\ell$). Natural hBN and h$^{11}$BN move the relay reach to $53\Delta x$ and $170\Delta x$ and the magnifier count to 72 and 232 points. Equation~\eqref{eq:main} also holds channel by channel for spherical lenses and coaxial crystalline lenses such as hBN.

Equation~\eqref{eq:main} also holds beyond the quasi-static limit. For transverse-magnetic (TM) waves in full Maxwell theory, rotating $\epsilon^{-1}$ gives the same decay with $k_t$ replaced by $(k_t^2-k_0^2\epsilon_{\max})^{1/2}$ ($\epsilon_{\max}=\max|\epsilon|$) over the evanescent zone (Theorem~2$''$, Sec.~S3 of Ref.~\cite{SM}), confirmed across $1.2\times10^5$ planar and 180 curved stacks~\cite{Ramakrishna2003,Smith2003,SM}. Transverse-electric near fields keep $G=1$~\cite{SM}.

\textit{One criterion, classical limits.}---With the one-bit rule, Eq.~\eqref{eq:main} gives
\begin{equation}
\ln(1/T_0)\ \le\ G\ln(CS) .
\label{eq:criterion}
\end{equation}
At $G=1$, this reproduces classical free-space limits (Sec.~S9 of Ref.~\cite{SM}): Abbe's step for a distant detector ($\ln(1/T_0)=0$ inside the passband and effectively infinite outside), Synge's near-field probe rule $d\lesssim\Delta x\ln S/(2\pi)$ at standoff $d$~\cite{Synge1928}, and the exponential radiation cost of small superdirective sources~\cite{Chu1948}.

\textit{Generalized Abbe theorem.}---Abbe's limit concerns a far-field detector. Magnification carries each channel there separately, so we write the theorem for a magnifier (relay follows the standoff rule above, and scattering obeys the same budget collectively; Sec.~S3 of Ref.~\cite{SM}).

In a magnifier, $k_t=|m|/r$ falls until the pattern propagates. On an input circle of circumference $\ell=2\pi r_{\rm in}$, harmonics $|m|\le m_{\max}$ resolve $N=2m_{\max}=\ell/\Delta x$ points spaced $\Delta x=\pi r_{\rm in}/m_{\max}$~\cite{ToraldoDiFrancia1955}. The finest harmonic $|m|=N/2$ decays fastest, with $\ln(1/T_0)=N\ln M$. Requiring it to propagate already at the lens exit in medium index $n$ ($m_{\max}/r_{\rm out}\le nk_0$, where $k_0=2\pi/\lambda_0$) gives $M\ge\lambda_0/(2n\Delta x)$~\cite{BornWolf,Jacob2006}. Inserting this minimum $M$ into the quasi-static Eq.~\eqref{eq:criterion} for non-resonant ends ($C\sim 1$, $\ln S\gg|\ln C|$) yields the generalized Abbe theorem (Sec.~S9 gives the full-Maxwell form):
\begin{equation}
N\ln\frac{\lambda_0}{2n\,\Delta x}\ \lesssim\ G\ln S,\qquad N=\frac{\ell}{\Delta x}.
\label{eq:abbe}
\end{equation}
The left side measures the imaging demand (point count times log super-resolution factor), and the right side is the material--signal budget (adding $\ln C$ to $\ln S$ for resonant ends).

Because $N=\ell/\Delta x$ depends on $\Delta x$, we solve Eq.~\eqref{eq:abbe} for a fixed field of view $\ell$ in closed form (Sec.~S9 of Ref.~\cite{SM}),
\begin{equation}
\Delta x_{\min}=\frac{\lambda_0}{2n}\,\frac{W(x)}{x}=\frac{\ell\,W(x)}{G\ln S},\qquad x=\frac{G\ln S}{N_A},
\label{eq:W}
\end{equation}
where $N_A=2n\ell/\lambda_0$ is the Abbe-limited point count in the field and $W$ is the Lambert function ($We^W=x$) [Fig.~\ref{fig:cap}(c)]. Wide fields ($N_A\gg G\ln S$, $x\ll1$) give $W(x)/x\to1$, recovering Abbe's limit $\Delta x\gtrsim\lambda_0/(2n)$ (with $n\to n\sin\alpha$ for a finite aperture) and explaining why field size dropped out of Abbe's law. At $G=1$, Eq.~\eqref{eq:W} reproduces the known logarithmic super-resolution of finite fields ($R-1\lesssim\ln S/N_A$ for $N_A\gg\ln S$)~\cite{ToraldoDiFrancia1955,Kosarev1990,BerteroDeMol1996}; the material factor $G$ and its ceilings are new.

In narrow fields ($x\gg1$), $W(x)\simeq\ln x-\ln\ln x$ varies slowly, so $\Delta x_{\min}=\ell W(x)/(G\ln S)$ scales nearly linearly with $\ell$ (with $\lambda_0$ entering logarithmically), replacing $\lambda_0$ by $\ell$ and $2n$ by $G\ln S$. Transparent media have $n\lesssim 4$~\cite{Shim2021}, whereas $G$ exceeds 100 in the best crystals. Figure~\ref{fig:cap}(c) plots Eq.~\eqref{eq:W} for guided waves and layered bounds in Au, Ag and h$^{11}$BN (Table~\ref{tab:materials}). Free space (dotted) gains only in fields of a few Abbe points, while low-loss materials push resolution over an order of magnitude below Abbe's limit for fields up to ${\sim}20$ wavelengths (h$^{11}$BN, $S=10^4$).

\textit{A design rule.}---Because $G$ and $S$ enter only as $G\ln S$, doubling $G$ is worth squaring $S$. Read in reverse, Eq.~\eqref{eq:abbe} is a material specification, $G\ge N\ln M/\ln S$, with $M=\lambda_0/(2n\Delta x)$. At $N=100$ and $M=100$, doubling $G$ from 50 to 100 cuts the required $S$ from $10^4$ to $10^2$. The same budget fixes the Shannon capacity. Summing $\log_2(1+ST_m)$ over all channels $m$ gives $I\simeq G(\ln^2S+\pi^2/3)/(2\ln2\,\ln M)$ bits per exposure~\cite{Miller2000,SM}. Exact sums give 15~bits in free space and 1,600~bits at $G=116$ ($M=100$, $S=10^4$).

\textit{Ceilings for every design.}---Each design class has its own $G$ in Eq.~\eqref{eq:main}, and we derive its ceiling (Secs.~S3 and S4 of Ref.~\cite{SM}), collected in Fig.~\ref{fig:universal} and Table~\ref{tab:materials}. Tips and tapers carry detail in a single guided wave~\cite{Stockman2004,Cang2015,Nikitin2016}. We show that such a wave reaches at most $G_{\rm wave}=(Q+Q^{-1})/2$, where $Q={\rm Re}\,k/{\rm Im}\,k$ is its wavenumber quality factor; for gap plasmons and slab polaritons $Q\approx|\epsilon_m'|/\epsilon_m''\approx G_{\rm mat}/2$, so $G_{\rm wave}\approx G_{\rm mat}/4$.

Since each radian of phase attenuates amplitude by $e^{-1/Q}$, the best guided wave gathers the least phase per $e$-fold of radius. Figure~\ref{fig:concept}(b) traces rays ($m=2$, $M=20$, $Q=10$) for three confinements $\kappa/|m|$ ($\kappa=|k|r$); the $45^\circ$ spiral keeps the largest amplitude. Figure~\ref{fig:concept}(c) shows why: phase per $e$-fold hits its minimum of $2|m|$ on the $45^\circ$ spiral, attained by a graded index $\propto1/r$~\cite{Babadjanyan2000}.

Matched layered hyperlenses reach the full $G_{\rm mat}$~\cite{Jacob2006,SalandrinoEngheta2006,Ramakrishna2003}. Figure~\ref{fig:universal}(a) plots decay per $e$-fold per $|m|$ against $\delta$: concentric layers with $\epsilon_d\approx|\epsilon_m'|$ (squares) sit on $\sin(\delta/2)$ (black), while 1,440 random stacks (grey) and single guided waves (dashed) decay faster.

Beyond loss, microstructure adds permittivity contrast $c=|\epsilon|_{\max}/|\epsilon|_{\min}$ as a second resource. In a 2D microstructure whose period is much finer than the detail, the field varies in angle mainly inside low-$|\epsilon|$ gaps, where the twisted flux leaks less. We prove $G\le G_{\rm mat}K$, with $K=(\langle|\epsilon|\rangle\langle|\epsilon|^{-1}\rangle)^{1/2}$ averaged over one period (Theorem~3, Sec.~S3 of Ref.~\cite{SM}). Since $K\le K_c=(\sqrt c+1/\sqrt c)/2$, the ceiling is $G^*=G_{\rm mat}K_c$. In Fig.~\ref{fig:universal}(a) the dash-dotted curve marks $\sin(\delta/2)/K_c$ for $|\epsilon_m|=15$ with air; tilted logarithmic-spiral layers reach it for $+m$ (diamonds)~\cite{Dong2013}, while radial wires (crosses) and $-m$ (triangles) stay above it. In Fig.~\ref{fig:universal}(b), spirals (diamonds) sit on $G=G_{\rm mat}K$ above 6,000 random laminates (grey), and pixel-by-pixel optimization from random noise reaches up to 85\% of it for $+m$ (circles, forming spiral arms in the inset) and less for $\pm m$ (triangles).

Scattering lenses and other structures without symmetry mix channels. In the quasi-static limit, we prove they carry no more information than an axisymmetric lens with $G_c=\pi G_{\rm mat}/[4\arctan(c^{-1/2})]$ (Theorems~4 and 5 in Sec.~S3 of Ref.~\cite{SM}, which also treats retarded fields; uniform dielectric leads carry an end factor $C_{\rm mix}=G_{\rm mat}^2$)~\cite{PiccininiSpagnolo1972}. For nearly matched h$^{11}$BN and ZnSe ($c=1.29$), $G_c=126$ exceeds $G_{\rm mat}$ by under $9\%$ in the decay figure of merit, so for these constituents concentric layers already sit near the decay ceiling of any 2D geometry.

Crystalline anisotropy adds a third resource: for in-plane principal axes of modulus ratio $L$, $G_{\rm cr}=G_{\rm mat}(\sqrt L+1/\sqrt L)$ (Theorem~7, Sec.~S3 of Ref.~\cite{SM}; $2G_{\rm mat}$ even at $L=1$, where spiral axes make $\epsilon_{\theta\theta}$ vanish). Spiral axes approach $G_{\rm cr}$ at small loss for one winding (bulk values in Table~\ref{tab:materials}), while radial axes give $G_{\rm mat}\sqrt L$ for both.

\begin{table}[t]
\caption{\textbf{Material figures of merit.} $G_{\rm mat}=1/\sin(\delta/2)$ for axisymmetric or planar composites with lossless dielectrics; $G^*=G_{\rm mat}(\sqrt c+1/\sqrt c)/2$ for fine-period 2D microstructures with air; $G_c$, arbitrary-2D capacity ceiling with air; $G_{\rm cr}=G_{\rm mat}(\sqrt L+1/\sqrt L)$ for in-plane crystal axes; $G_{\rm wave}=(Q+Q^{-1})/2$ for single guided waves. Data: bulk metals~\cite{JohnsonChristy1972} ($5~\text{nm}$ Ag: $G_{\rm mat}\approx 8$); hBN at $1{,}500~\text{cm}^{-1}$ (axial optic axis for $G_{\rm mat}$, in-plane for $G_{\rm cr}$)~\cite{Giles2018}. See Secs.~S3D and S10 of Ref.~\cite{SM} for $\alpha$-MoO$_3$ ($G_{\rm cr}=48$) and graphene/hBN ($G_{\rm wave}=12.5$).}
\label{tab:materials}
\begin{ruledtabular}
\begin{tabular}{lccccccc}
Platform & $\lambda_0$ ($\mu$m) & $G_{\rm mat}$ & $G^*$ & $G_c$ & $G_{\rm cr}$ & $Q$ & $G_{\rm wave}$\\
\hline
Au & 0.633 & 19 & 35 & 52 & -- & 9.3 & 4.7\\
Ag & 0.633 & 76 & 172 & 260 & -- & 38 & 19\\
Ag & 0.365 & 21 & 23 & 29 & -- & 10.5 & 5.3\\
SiC & 11.1 & 35 & 47 & 65 & -- & 17 & 8.5\\
hBN & 6.67 & 36 & 46 & 63 & 73 & 18 & 9.0\\
h$^{11}$BN & 6.67 & 116 & 151 & 206 & 237 & 60 & 30\\
\end{tabular}
\end{ruledtabular}
\end{table}

\textit{Low-loss materials.}---Because geometry faces these ceilings, nanometer resolution hinges on low-loss materials (Table~\ref{tab:materials})~\cite{Shim2021}. Surface scattering limits thin silver ($G_{\rm mat}\approx8$ for 5-nm films at 633~nm)~\cite{Kreibig1995}, whereas polar crystals avoid free-electron damping. Between $\omega_{\rm TO}$ and $\omega_{\rm LO}$, $G_{\rm mat}$ peaks near $(\omega_{\rm LO}-\omega_{\rm TO})/\gamma$ ($\gamma$: phonon damping), rising at $\lambda_0=6.67~\mu$m from 36 in natural hBN to 116 in h$^{11}$BN (peak 118; Sec.~S10 of Ref.~\cite{SM})~\cite{Giles2018}.

As a full-wave test, Sec.~S11 of Ref.~\cite{SM} designs a 190-layer cylindrical h$^{11}$BN--ZnSe hyperlens ($M\approx100$ from a 1.26-$\mu$m field into ZnSe, assuming bulk damping in 5-nm rings). Under equal admitted power and phase-resolved collection, all 93 propagating orders ($|m|\le46$) exceed one bit, resolving 13.7~nm ($\lambda_0/490$; 14-nm incoherent pairs; 33~nm into air), above Eq.~\eqref{eq:W} (10--11~nm at effective $G\approx60$--70) due to the outer-radius cutoff $|m|=46$ [Fig.~\ref{fig:cap}(c), stars].

\textit{Outlook.}---Putting the loss factor $G$ in place of refractive index turns any imaging target into a material specification, pointing nanoscopy toward isotopically purified polar crystals. The same bound governs demagnifying lithography (Sec.~S9), while optical gain trades exponential decay for linear amplifier noise (Sec.~S8 of Ref.~\cite{SM}).

\begin{acknowledgments}
This work was supported by NIH R01 grant 5R01HG014004. All analysis and figure-generation scripts are provided in \texttt{supporting\_code.zip} (Sec.~S12 of Ref.~\cite{SM}).
\end{acknowledgments}

\bibliography{refs}

\end{document}


\title{Supplemental Material for ``A generalized Abbe theorem for optical resolution''}
\maketitle

\noindent This Supplement presents the full proofs, exact solutions, material data, and numerical simulations supporting the main text. All scripts and precomputed results reside in \texttt{supporting\_code.zip} (Sec.~S12). Table~\ref{tab:summary} provides a summary of the Supplemental Material, linking each equation, figure, and design result of the main text to the corresponding sections, theorems, and scripts below.

\begin{table}[ht]
\singlespacing
\caption{Summary of the Supplemental Material.}
\label{tab:summary}
\footnotesize
\begin{ruledtabular}
\begin{tabular}{>{\raggedright\arraybackslash}p{0.34\textwidth}>{\raggedright\arraybackslash}p{0.12\textwidth}>{\raggedright\arraybackslash}p{0.20\textwidth}>{\raggedright\arraybackslash}p{0.26\textwidth}}
Main-text item & SM section & Theorem / equation & Primary scripts\\ \hline
Twisted flux \& decay law, Eqs.~(1)--(3) & S2, S3A, S5 & Theorems 1, 2 & \texttt{c7}, \texttt{c9}, \texttt{c10}\\
Full-Maxwell TM/TE bounds & S3A & Theorem 2$''$, Eq.~(\ref{eq:smmaxwell}) & \texttt{c14}, \texttt{c14b}, \texttt{c15}, \texttt{make\_figS2\_maxwell.py}\\
One-bit rule, Abbe law, $W(x)$, Eqs.~(4)--(6) & S9 & Eqs.~(\ref{eq:budgetS})--(\ref{eq:abbeMax}) & \texttt{c32\_free\_space.py}\\
Free-space limits (Abbe, Synge, Chu) & S9 & Eq.~(\ref{eq:reach}) & \texttt{c32\_free\_space.py}\\
Fig.~1 (Shannon form \& resolution) & S9, S10, S11 & Eq.~(\ref{eq:abbeS}) & \texttt{make\_fig1.py}\\
Fig.~2 (complex power \& $45^\circ$ spiral) & S3A, S4, S6 & Theorems 2, 8 & \texttt{c8}, \texttt{make\_figs2\_3.py}\\
Fig.~3 (material \& microstructure) & S3A, S3B, S8 & Theorems 2, 3 & \texttt{c10}, \texttt{c16}, \texttt{c19}, \texttt{c20}\\
Scattering \& arbitrary 2D/3D geometries & S3C & Theorems 4--6 & \texttt{c23}--\texttt{c28}\\
Anisotropic crystals ($G_{\rm cr}$) & S3D & Theorem 7, Eq.~(\ref{eq:crystal}) & \texttt{c30}, \texttt{c31}\\
Table I \& reststrahlen material rule & S3, S4, S10 & Eq.~(\ref{eq:rule}) & \texttt{c29}, \texttt{c31}\\
h$^{11}$BN--ZnSe lens (13.7~nm / 14~nm) & S11 & Table~\ref{tab:laminate}, Fig.~\ref{fig:hbnlens} & \texttt{fullwave/hbn\_*}, \texttt{make\_figS7\_hbn\_lens.py}\\
Lithography \& optical gain (Outlook) & S8, S9 & Eq.~(\ref{eq:gain}) & \texttt{c7\_twisted\_flux.py}\\
\end{tabular}
\end{ruledtabular}
\end{table}

\paragraph*{Overview.}
Section~S1 defines the geometry and loss angles, and Section~S2 establishes the master twisted-flux inequality (Theorem~1). Section~S3 develops the material limits across four subsections: axisymmetric, planar, uniaxial, and full-Maxwell bounds in S3A (Theorems~2, 2$'$, and 2$''$); periodic microstructures in S3B (Theorem~3); arbitrary geometries and capacity in S3C (Theorems~4--6); and anisotropic crystals in S3D (Theorem~7).

Section~S4 derives the single-guided-wave ceiling (Theorem~8), and Section~S5 converts twisted flux into transmitted power. Section~S6 explains the $45^\circ$ spiral optimum via ray optics, Section~S7 collects exact scale-invariant lenses, and Section~S8 treats wire media, optical gain, and diffusive waves (Theorem~9). Finally, Section~S9 derives the Shannon capacity and generalized Abbe theorem, Section~S10 compiles the material data, Section~S11 details the full-wave h$^{11}$BN designs, and Section~S12 summarizes the numerical simulations and supporting code.

\section{S1. Setting and notation}
A magnifying lens carries the optical field from an inner radius $r_{\rm in}$, near the object, to an outer radius $r_{\rm out}=Mr_{\rm in}$. We work with the logarithmic radius
\begin{equation}
u=\ln r ,
\end{equation}
so that magnification by a factor $M$ corresponds to a distance $\ln M$ in $u$. A field with angular dependence $e^{im\varphi}$ is called channel $m$. Without a lens, channel $m$ is a bare two-dimensional multipole $r^{-|m|}$, whose power decays as $M^{-2|m|}$. We define the lens figure of merit $G$ by writing its power decay as $M^{-2|m|/G}$, so free space has $G=1$.

This framework covers magnifying, transformation-optics, and scattering lenses alike. Representative examples include spherical hyperlenses~\cite{RamakrishnaPendry2004,Rho2010}, surface-plasmon and coordinate-transformation magnifiers~\cite{Smolyaninov2005,KildishevShalaev2008,TsangPsaltis2008}, and far-field superlenses~\cite{Durant2006}.

Two loss angles appear throughout this Supplement. The \emph{material loss angle} $\delta$ describes a lossy constituent of permittivity $\epsilon_m=|\epsilon_m|e^{i(\pi-\delta)}$, with $\delta\simeq\epsilon_m''/|\epsilon_m'|$ for low-loss metals and polar crystals. The \emph{guided-wave loss angle} $\phi=\arg k$ describes a guided wave of complex local wavenumber $k$, related to its spatial quality factor by $Q={\rm Re}\,k/{\rm Im}\,k=\cot\phi$.

\section{S2. The twisted flux: one inequality behind all results}
All results follow from one elementary inequality for the radial equation
\begin{equation}
(p\,\psi')'+(s-p\,m^2)\,\psi=0 ,\qquad '=d/du ,
\label{eq:gen}
\end{equation}
for the amplitude $\psi(u)$ of channel $m$, $\psi(u)e^{im\varphi}$, with complex coefficients $p(u)$ (gradient term) and $s(u)$ (potential term). For example, $p=\epsilon$, the local permittivity, and $s=0$ for quasi-statics, and $p>0$, $s=pk^2r^2$ for a guided wave.

\paragraph*{Theorem 1 (twisted flux).} Suppose an angle $\tau$ and a number $s_0>0$ exist such that, for all $u$,
\begin{equation}
\sin(\tau-\arg p)\ \ge\ s_0 ,\qquad \sin(\arg s-\tau)\ \ge\ 0 .
\label{eq:sector}
\end{equation}
Then the twisted flux $\F_\tau=\mathrm{Im}\big(e^{-i\tau}\psi^*p\,\psi'\big)$ obeys
\begin{equation}
\F_\tau'\ \le\ -2|m|\,s_0\,|\F_\tau| .
\label{eq:main_ineq}
\end{equation}

\noindent\emph{Proof.} Differentiate and use Eq.~(\ref{eq:gen}):
\begin{equation}
\begin{aligned}
\F_\tau'&=\mathrm{Im}\!\left[e^{-i\tau}\left(p|\psi'|^2+(pm^2-s)|\psi|^2\right)\right] \\
&=-|p|\sin(\tau-\arg p)\left(|\psi'|^2+m^2|\psi|^2\right)-|s|\sin(\arg s-\tau)\,|\psi|^2 .
\end{aligned}
\end{equation}
By Eq.~(\ref{eq:sector}), $\F_\tau'\le-s_0|p|(|\psi'|^2+m^2|\psi|^2)$. The arithmetic--geometric-mean (AM--GM) inequality gives $|\psi'|^2+m^2|\psi|^2\ge2|m||\psi||\psi'|$, and $|\F_\tau|\le|p||\psi||\psi'|$. Combining these gives Eq.~(\ref{eq:main_ineq}). $\square$

\paragraph*{Meaning.} The ordinary flux ($\tau=0$) is conserved in a lossless region even while the field tunnels, so it cannot measure decay. Rotating the flux by $\tau$ makes every term of the energy budget dissipative, and the stored gradient energy $|p|(|\psi'|^2+m^2|\psi|^2)$ then sets a guaranteed decay rate. Equation~(\ref{eq:main_ineq}) integrates to
\begin{equation}
\F_\tau(u_2)\ \le\ \F_\tau(u_1)\,e^{-2|m|s_0(u_2-u_1)}\qquad(\F_\tau(u_1)>0),
\end{equation}
i.e., a decay of at least $M^{-2|m|s_0}$ over a magnification $M$, so $G=1/s_0$. Table~\ref{tab:cases} lists the three choices of $\tau$ used below. The identity is a rotated Green identity of the type used for non-self-adjoint Sturm--Liouville problems~\cite{Sims1957,Brown1999}.

\begin{table}[ht]
\singlespacing
\caption{The three applications of Theorem 1. $\epsilon_d>0$ is the permittivity of the lossless dielectrics; for the guided wave, $\kappa=|k|r$ is its dimensionless wavenumber and $\phi$ its phase, $Q=\cot\phi$.}
\label{tab:cases}
\footnotesize
\begin{ruledtabular}
\begin{tabular}{p{0.27\textwidth}p{0.24\textwidth}ccc}
case & coefficients & $\tau$ & $s_0$ & figure of merit $G=1/s_0$\\ \hline
one lossy material + dielectrics (quasi-static) & $p=\epsilon\in\{\epsilon_m,\epsilon_d\}$, $s=0$ & $\pi-\delta/2$ & $\sin(\delta/2)$ & $1/\sin(\delta/2)\simeq2|\epsilon'|/\epsilon''$\\
single guided wave & $p>0$, $s=p\kappa^2e^{2i\phi}$ & $2\phi$ & $\sin2\phi$ & $(Q+Q^{-1})/2$\\
diffusive waves (heat, diffuse light) & $p>0$, $\pi/2\le\arg s\le\pi$ & $\pi/2$ & 1 & 1\\
\end{tabular}
\end{ruledtabular}
\end{table}

\paragraph*{Coordinate-free form (main-text Eqs.~(1)--(3)).} Wherever $\nabla\cdot(\epsilon\nabla\Phi)=0$, the complex power flux $\Phi^*\epsilon\nabla\Phi$ has divergence $\epsilon|\nabla\Phi|^2$. Rotating this flux gives $\bm J_\tau={\rm Im}(e^{-i\tau}\Phi^*\epsilon\nabla\Phi)$, which obeys $\nabla\cdot\bm J_\tau=-|\epsilon|\sin(\tau-\arg\epsilon)|\nabla\Phi|^2$. Its normal component is continuous across every interface because $\Phi$ and $\epsilon\,\partial_n\Phi$ are continuous. When every $\arg\epsilon$ lies in $[0,\pi-\delta]$, the rotation $\tau=\pi-\delta/2$ sits at right angles to the sector bisector and gives $\sin(\tau-\arg\epsilon)\ge\sin(\delta/2)=1/G_{\rm mat}$.

Now consider one conserved transverse harmonic of wavenumber $k_t$ advancing along a coordinate $s$. Integrating over a planar or cylindrical cross-section of constant $s$ eliminates transverse divergence. Applying the AM--GM step of Theorem~1 gives $|\nabla\Phi|^2=|\partial_s\Phi|^2+k_t^2|\Phi|^2\ge2k_t|\Phi||\partial_s\Phi|\ge2k_t|J_{\tau,s}|/|\epsilon|$, where $J_{\tau,s}$ is the $s$-component of $\bm J_\tau$. Hence the section flux $\F_\tau=\int J_{\tau,s}\,dA$ obeys $d\F_\tau/ds\le-(2k_t/G_{\rm mat})|\F_\tau|$.

Converting $\F_\tau$ into transmitted power (Sec.~S5) yields $T\le C\,T_0^{1/G}$ with $T_0=\exp(-2\int k_t\,ds)$, which is the free-space transmission along the same path. For flat stacks, $s=z$ and $k_t=|k_x|$, giving $T_0=e^{-2|k_x|d}$. For cylinders, $s=r$ and $k_t=|m|/r$, giving $T_0=M^{-2|m|}$, and the map $u=\ln r$ connects the two geometries (Sec.~S3A). Theorems~4--6 (Sec.~S3C) extend this bound to spheres and asymmetric structures in collective form.

\section{S3. Material limit: curved lenses, flat stacks, uniaxial crystals, Maxwell's equations, and any microstructure}

\subsection*{S3A. Axisymmetric, planar, uniaxial, and full-Maxwell bounds (Theorems 2, \texorpdfstring{2$'$, 2$''$}{2', 2''})}
\paragraph*{Theorem 2.} Consider the quasi-static field, $\nabla\cdot(\epsilon\nabla\Phi)=0$, in a structure that is symmetric about an axis and made of one lossy material ($\epsilon_m=|\epsilon_m|e^{i(\pi-\delta)}$) and any number of lossless dielectrics ($\epsilon_d>0$), in any arrangement. Then every azimuthal channel $m$ decays by at least $M^{-2|m|\sin(\delta/2)}$ over a magnification $M$, i.e., $G_{\rm mat}=1/\sin(\delta/2)$.

\noindent\emph{Proof.} Use spherical coordinates with $u=\ln r$ and define the twisted flux through a sphere,
\begin{equation}
\F_\tau(u)=r\oint\mathrm{Im}\big(e^{-i\tau}\Phi^*\epsilon\,\partial_u\Phi\big)\,d\Omega .
\end{equation}
In these coordinates the field equation reads $\partial_u(r\epsilon\,\partial_u\Phi)=-r\,\nabla_\Omega\cdot(\epsilon\nabla_\Omega\Phi)$. Differentiating $\F_\tau$ and integrating by parts on the sphere gives
\begin{equation}
\F_\tau'=r\oint\mathrm{Im}\big(e^{-i\tau}\epsilon\big)\left(|\partial_u\Phi|^2+|\nabla_\Omega\Phi|^2\right)d\Omega .
\end{equation}
Interfaces add nothing, because $\Phi$ and $\epsilon\,\partial_n\Phi$ are continuous. With $\tau=\pi-\delta/2$, the dielectrics (phase $0$) and the lossy material (phase $\pi-\delta$) contribute equally: $\mathrm{Im}(e^{-i\tau}\epsilon)=-|\epsilon|\sin(\delta/2)$ everywhere. For channel $m$, $|\nabla_\Omega\Phi|^2\ge|\partial_\varphi\Phi|^2/\sin^2\theta\ge m^2|\Phi|^2$. The steps of Theorem 1 then give $\F_\tau'\le-2|m|\sin(\delta/2)|\F_\tau|$. The 2D version, with concentric cylinders, is identical. $\square$

\paragraph*{Complex-power picture.} Write $\mathcal{P}(u)=r\oint\Phi^*\epsilon\,\partial_u\Phi\,d\Omega$, so that $\F_\tau={\rm Im}(e^{-i\tau}\mathcal{P})$. Gauss's theorem gives $\mathcal{P}'=r\oint\epsilon(|\partial_u\Phi|^2+|\nabla_\Omega\Phi|^2)\,d\Omega$. Thus $\mathcal{P}$ advances by a sum of elements, each of length $|\epsilon||\nabla\Phi|^2$ and direction $\arg\epsilon$. In a dielectric this weight is the electrostatic energy density. In a low-loss dispersive material with $\epsilon'<0$, it is a lower bound on the Brillouin energy density because $d(\omega\epsilon')/d\omega>2+|\epsilon'|$ there~\cite{LandauLifshitz}. We call it the stored energy in this sense.

With one lossy material and dielectrics, these directions lie in the fan $[0,\pi-\delta]$, whose bisector is $\beta=(\pi-\delta)/2$. Every element projects onto $\beta$ by at least $\cos[(\pi-\delta)/2]=\sin(\delta/2)$ of its length. Because $\F_\tau=-{\rm Re}(e^{-i\beta}\mathcal{P})$ is the component of $\mathcal{P}$ opposite to $\beta$, it falls by at least $\sin(\delta/2)$ times the stored energy, which itself is at least $2|m|\,r\oint|\epsilon||\Phi||\partial_u\Phi|\,d\Omega\ge2|m||\mathcal{P}|\ge2|m||\F_\tau|$. Without loss ($\delta=0$), the directions are $0$ and $\pi$ along the edge of the upper half-plane. The bisector is then the imaginary axis, and $\F_\tau=-{\rm Im}\,\mathcal{P}$ is the conserved outward power (for $e^{-i\omega t}$, ${\rm Im}\,\mathcal{P}'=r\oint{\rm Im}\,\epsilon\,|\nabla\Phi|^2d\Omega\ge0$), so no decay is enforced.

\noindent\emph{Dissipation and reactive power.} We can split $\mathcal{P}'$ into its active and reactive parts. The absorbed power per $e$-fold is $\mathcal{D}=({\rm Im}\,\mathcal{P})'=r\oint\epsilon''|\nabla\Phi|^2d\Omega\ge0$, while the outward active power is $-{\rm Im}\,\mathcal{P}$. The reactive power changes by $\mathcal{R}=({\rm Re}\,\mathcal{P})'=r\oint\epsilon'|\nabla\Phi|^2d\Omega$, which is positive in dielectrics and negative in the lossy medium.

Together these parts satisfy $-\F_\tau'=\cos(\delta/2)\,\mathcal{D}+\sin(\delta/2)\,\mathcal{R}\ge\sin(\delta/2)\,\mathcal{W}$, where $\mathcal{W}=r\oint|\epsilon||\nabla\Phi|^2d\Omega$. A lossless dielectric enters only through $\mathcal{R}$, so the lossy constituent can cancel that reactive power only while dissipating energy. The twisted flux tracks their combined sum, which is bounded below by $\sin(\delta/2)\,\mathcal{W}$. This gives the exact form of the statement that carrying subwavelength detail requires stored energy, a fixed fraction of which is lost. It complements reactive-energy and absorptive bounds for antennas, cloaks, and wave tunneling~\cite{McLean1996,Hashemi2010,Miller2016,MillerKuangMiller2025}.

\paragraph*{Uniaxial crystals, films, and tapers (Theorem 2$'$).} Let every constituent be uniaxial with its optic axis along the symmetry axis $z$, so $\bar\epsilon={\rm diag}(\epsilon_t,\epsilon_t,\epsilon_z)$ (isotropic media have $\epsilon_t=\epsilon_z$). Arrange these materials in any axisymmetric geometry in $(\rho,z)$. For a field $\Phi(\rho,z)e^{im\varphi}$ with $u=\ln\rho$,
\begin{equation}
\partial_u(\epsilon_t\partial_u\Phi)-m^2\epsilon_t\Phi+\rho^2\partial_z(\epsilon_z\partial_z\Phi)=0 .
\end{equation}
Define the twisted flux through the coaxial cylinder $\rho=$ const as $\F_\tau(u)=\int{\rm Im}(e^{-i\tau}\Phi^*\epsilon_t\partial_u\Phi)\,dz$, assuming fields that decay or are periodic in $z$. Integrating by parts in $z$ yields
\begin{equation}
\F_\tau'=\int\Big[{\rm Im}(e^{-i\tau}\epsilon_t)\big(|\partial_u\Phi|^2+m^2|\Phi|^2\big)+\rho^2\,{\rm Im}(e^{-i\tau}\epsilon_z)|\partial_z\Phi|^2\Big]dz .
\end{equation}
Interfaces of any shape add no boundary terms. This identity is simply the divergence theorem in the $(u,z)$ plane for $\Phi^*(\epsilon_t\partial_u\Phi,\rho^2\epsilon_z\partial_z\Phi)$, whose normal component is continuous everywhere.

Suppose $\sin(\tau-\arg\epsilon_t)\ge s_0$ and $\sin(\tau-\arg\epsilon_z)\ge0$ in every constituent. The last term is then non-positive, and Theorem~1 yields $\F_\tau'\le-2|m|s_0|\F_\tau|$. For a single crystal with in-plane loss angle $\delta_t$ [$\epsilon_t=|\epsilon_t|e^{i(\pi-\delta_t)}$] combined with lossless dielectrics, choosing $\tau=\pi-\delta_t/2$ gives $s_0=\sin(\delta_t/2)$ whenever $0\le\arg\epsilon_z\le\pi-\delta_t/2$. In the upper reststrahlen band of hexagonal boron nitride (hBN), $\epsilon_z\approx3$ with negligible loss, so $G_{\rm mat}=1/\sin(\delta_t/2)$. At 1500~cm$^{-1}$, this gives 116 for isotopically enriched h$^{11}$BN and 36 for natural hBN (Sec.~S10), covering films, tapers, substrates, and concentric rings alike.

To test Theorem~2$'$ numerically (\texttt{c13\_uniaxial\_film.py}), we solved the uniaxial channel equation by finite volumes for 24 random structures and 12 designed ones [Fig.~\ref{fig:maxwell}(c)]. The random geometries include tapered h$^{11}$BN films, concentric dielectric rings, substrates, superstrates, and inclusions. In every case, the discrete identity holds to $10^{-10}$, the sector margin is at least 1.02, and the decay bound holds at every radius.

In these tests, thin films decay 15 to 170 times faster than the bound because their $z$-gradient energy dissipates without carrying angular detail. An optimal self-similar taper reaches the single-wave limit $G_{\rm wave}\approx G_{\rm mat}/4$ (Sec.~S4). By contrast, a $z$-independent laminate obeys the isotropic channel equation with $\epsilon=\epsilon_t$ and saturates the full bound (\texttt{c10}, Sec.~S12); the laminate samples in \texttt{c13} decay faster only because their source is localized in $z$.

\paragraph*{The hyperlens reaches the bound.} A concentric laminate of the lossy material and a dielectric with metal filling fraction $f$ acts as an effective uniaxial medium,
\begin{equation}
\epsilon_\theta=f\epsilon_m+(1-f)\epsilon_d ,\qquad \frac{1}{\epsilon_r}=\frac{f}{\epsilon_m}+\frac{1-f}{\epsilon_d} ,
\end{equation}
whose channels scale as $r^{\pm|m|\sqrt{\epsilon_\theta/\epsilon_r}}$. Minimizing the decay rate $\mathrm{Re}\sqrt{\epsilon_\theta/\epsilon_r}$ over $f$ and $\epsilon_d$ yields $\sin(\delta/2)$ to within $10^{-15}$ for every loss angle $\delta$ between $0.5^\circ$ and $30^\circ$. The optimum occurs at $f=1/2$ and $\epsilon_d=|\epsilon_m|$, where $\epsilon_\theta/\epsilon_r=\sin^2(\delta/2)$. This is the matched multilayer of Ramakrishna \textit{et al.}~\cite{Ramakrishna2003}; related loss trade-offs in hyperbolic and canalizing multilayers are also analyzed in Refs.~\cite{Belov2005,Hoffman2007,Jackson2024}.

\paragraph*{Detuned laminate.} Let $\eta=\epsilon_d/|\epsilon_m'|$ at equal filling ($f=1/2$). Expanding $\sqrt{\epsilon_\theta/\epsilon_r}=(x+1)/(2\sqrt x)$ with $x=\epsilon_m/\epsilon_d$ to first order in $\epsilon_m''$ gives a decay rate of $|m|\sin(\delta/2)(1+\eta)/(2\sqrt\eta)$ per $e$-fold. Thus $G=G_{\rm mat}\,2\sqrt\eta/(1+\eta)$, which stays above $0.99\,G_{\rm mat}$ whenever $\eta\le1.3$. For h$^{11}$BN paired with ZnSe at 1500~cm$^{-1}$ ($\eta=1.29$), the exact effective-medium optimum is $G=115.5$ at $f=0.50$, compared with $G_{\rm mat}=116.4$. Since $\epsilon_\theta=0.66+0.04i>0>\epsilon_r'$, this stack operates as a far-field hyperlens.

\paragraph*{Reaching the far field.} Theorem~2 is quasi-static, whereas a practical imaging lens must also carry its magnified channels into the far field. In a concentric laminate, the transverse-magnetic (TM) dispersion obeys $k_r^2/\epsilon_\theta+k_\theta^2/\epsilon_r=k_0^2$, with $k_0=2\pi/\lambda_0$. Channels propagate outward to the exit only in the hyperlens regime $\epsilon_\theta>0>\epsilon_r$, which requires $\epsilon_d>|\epsilon_m'|$. In the opposite regime ($\epsilon_\theta<0<\epsilon_r$), each channel cuts off once $m/(k_0r)<\sqrt{\epsilon_r}$. Because $|\epsilon_m'|$ of silver in the visible exceeds the permittivity of all transparent dielectrics, visible silver laminates fail to radiate, confining silver hyperlenses to the near ultraviolet.

We verified this constraint using exact full-wave Bessel transfer matrices in 80-digit arithmetic for outgoing waves into glass (\texttt{fullwave/fw\_laminate.py}). At 633~nm, laminates of 5-nm silver or gold films with $\epsilon_d=11$ spanning radii from $40~\text{nm}$ to $0.7~\mu\text{m}$ yield power exponents $\ln(1/T_m)$ of 23--26 for Ag and 16--17 for Au. Every channel sits far above $\ln S=9.2$ ($S=10^4$, Sec.~S9), so none survives.

At 365~nm, a stack of 10-nm silver films with $\epsilon_d=2.75$ gives exponents of 6.3--9.6 for $m=0$--11, retaining roughly 20 channels. Quasi-static models of these stacks agree with the full-wave solutions only in the innermost, deeply subwavelength region.

\begin{figure}[ht]
\includegraphics[width=\textwidth]{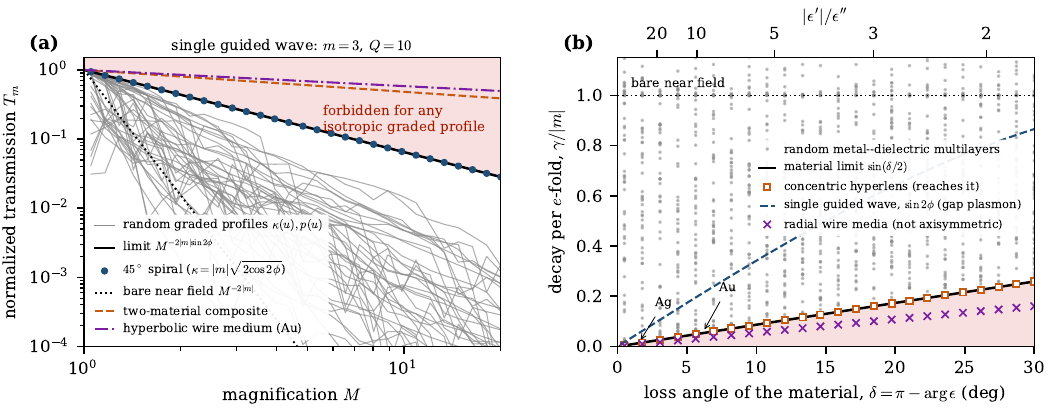}
\caption{(a) Normalized transmission of channel $m=3$ through 40 randomly graded media [random piecewise-linear $\kappa(u)\in[0,12]$ and $p(u)\in[0.2,5]$] at $Q=10$ (grey), compared with the single-wave limit (black). The shaded region is forbidden. The uniform $45^\circ$ profile (dots) reaches the limit; the bare near field (dotted) lies far below. A two-material composite (dashed) and a hyperbolic wire medium (dash-dotted) break the hypotheses and enter the forbidden region. (b) Decay per $e$-fold, $\gamma/|m|$, versus loss angle $\delta$. Random metal--dielectric multilayers (grey) never fall below the material limit $\sin(\delta/2)$ (black), which concentric hyperlenses reach (squares). A single guided wave decays as $\sin2\phi$ (dashed). Radial wire media (crosses) are not axisymmetric and fall below the limit (Sec.~S8). The dotted line marks the bare near field.}
\label{fig:s1}
\end{figure}

\begin{figure}[ht]
\includegraphics[width=\textwidth]{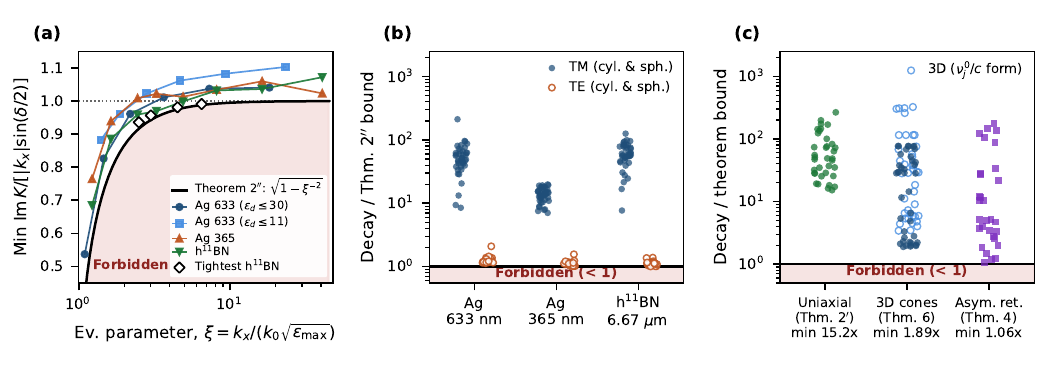}
\caption{Numerical simulations testing full-Maxwell, uniaxial, 3D, and asymmetric bounds. (a) Retarded planar stacks (Theorem~2$''$, $1.2\times10^5$ random stacks, \texttt{c14\_planar\_retarded.py}): minimum normalized TM Bloch decay versus $\xi=k_x/(k_0\sqrt{\epsilon_{\max}})$ across four material sets, alongside differential-evolution tightest h$^{11}$BN laminates (diamonds, \texttt{c14b\_planar\_tight.py}) hugging Theorem~2$''$'s lower bound $\sqrt{1-\xi^{-2}}$ (black; shaded region forbidden). (b) Full-wave curved cylindrical and spherical stacks (Theorem~2$''$, 180 stacks, \texttt{c15\_maxwell\_bound.py}): ratio of integrated decay to Theorem~2$''$ bound for TM (filled circles, $\ge7\times$) and TE (open circles, tight down to $1.005\times$). (c) Additional theorem tests: uniaxial $(\rho,z)$ films and tapers (Theorem~2$'$, 36 structures, \texttt{c13\_uniaxial\_film.py}), 3D conical lenses (Theorem~6, 40 cones, exact $\nu_j$ filled and $\nu_j^0/c$ open, \texttt{c27\_3d\_cones.py}), and asymmetric retarded Floquet cells (Theorem~4 extension, 30 cells, \texttt{c28\_retarded\_anygeom.py}, \texttt{c28b}). Every simulated structure stays above the forbidden boundary (ratio 1).}
\label{fig:maxwell}
\end{figure}

\paragraph*{Numerical simulations testing Theorem 2.} We computed exact transfer-matrix Bloch exponents for 20\,000 random metal--dielectric multilayers with 2 to 6 layers per period, arbitrary thicknesses, $\epsilon_d\in[1,30]$, and $m=1$--7. No stack falls below the bound [Fig.~\ref{fig:s1}(b)]. The smallest ratio to the bound is 1.00002 for Ag and Au at 633~nm, and 1.28 for Ag at 1550~nm (Sec.~S12). Figure~3(a) of the main text displays 1440 additional random stacks, with 60 samples at each of 24 loss angles for $|\epsilon_m|=15$ (\texttt{c10\_material\_fig.py}).

\paragraph*{Flat stacks.} In two dimensions, the radial channel equation in $u=\ln r$, $(\epsilon\Phi')'-m^2\epsilon\Phi=0$, is identical to that of a planar stratified stack with transverse wavenumber $k_x=m$ and depth $z=u$~\cite{PendryRamakrishna2002}. Theorem~2 therefore holds verbatim for any quasi-static stack of one isotropic absorber and lossless dielectrics, periodic or not. In every such stack, $\F_\tau$ decays at least as $e^{-2|k_x|\sin(\delta/2)z}$, and every Bloch wave $e^{ik_zz}$ satisfies ${\rm Im}\,k_z\ge|k_x|\sin(\delta/2)$. The multilayer simulations above are precisely planar Bloch calculations of this form.

The situation changes for uniaxial flat layers whose optic axis points along the stacking direction $z$. The field equation becomes $(\epsilon_z\Phi')'=k_x^2\epsilon_t\Phi$, where primes denote $d/dz$. Choosing $\F={\rm Im}(e^{-i\tau}\Phi^*\epsilon_z\Phi')$ with $\tau=\pi-\delta_t/2$ gives $\F'\le-\sin(\delta_t/2)(|\epsilon_z||\Phi'|^2+k_x^2|\epsilon_t||\Phi|^2)$. Applying the AM--GM inequality then yields ${\rm Im}\,k_z\ge|k_x|\sin(\delta_t/2)\min(1,|\epsilon_t/\epsilon_z|^{1/2})$, minimized across all layers. A homogeneous h$^{11}$BN slab in this orientation saturates this lower rate, with ratio $|\epsilon_t/\epsilon_z|^{1/2}=0.86$, 0.77, and 0.60 at 1540, 1550, and 1570~cm$^{-1}$. Thus the isotropic bound does not extend directly to flat uniaxial slabs with $z$-aligned axes, whereas coaxial cylinders (Theorem~2$'$) remain unaffected.

\paragraph*{Maxwell's equations (Theorem 2$''$).} In structures layered in planes, cylinders, or spheres, transverse-electric (TE) and TM fields decouple completely. Each TM channel obeys one scalar equation for $\psi$, where $\psi$ is $H_y$ for planes ($a=0$, $r\to z$, $\ell\to k_x$), $H_z$ for cylinders ($a=1$, $\ell=m$), or the TM Debye potential $\psi=r\Pi$ for spheres [$a=0$, $\ell^2=l(l+1)$]:
\begin{equation}
(r^a\epsilon^{-1}\psi')'=r^a\big(\ell^2\epsilon^{-1}/r^2-k_0^2\big)\psi .
\end{equation}
For planar stacks, this simplifies to $(\epsilon^{-1}\psi')'=(k_x^2\epsilon^{-1}-k_0^2)\psi$, and in all cases $r^a\epsilon^{-1}\psi'$ is continuous across interfaces. Defining the twisted flux $\F=r^a{\rm Im}(e^{-i\tau}\psi^*\epsilon^{-1}\psi')$ yields
\begin{equation}
\frac{d\F}{dr}=r^a\Big[{\rm Im}(e^{-i\tau}\epsilon^{-1})\big(|\psi'|^2+\ell^2|\psi|^2/r^2\big)+k_0^2\sin\tau\,|\psi|^2\Big].
\end{equation}
Because the phases of $\epsilon^{-1}$ are $0$ in dielectrics and $-(\pi-\delta)$ in the absorber, setting $\tau=\delta/2$ makes ${\rm Im}(e^{-i\tau}\epsilon^{-1})=-|\epsilon|^{-1}\sin(\delta/2)$ everywhere. Although the retardation term $k_0^2\sin(\delta/2)|\psi|^2$ carries the opposite sign, we have $|\epsilon|^{-1}\ell^2/r^2-k_0^2\ge|\epsilon|^{-1}(\ell^2-k_0^2r^2\epsilon_{\max})/r^2$, where $\epsilon_{\max}=\max|\epsilon|$. Setting $\kappa^2=\ell^2-k_0^2r^2\epsilon_{\max}>0$ and using $|\F|\le r^a|\epsilon|^{-1}|\psi||\psi'|$, the AM--GM step gives
\begin{equation}
\frac{d\F}{d\ln r}\le-2\sin(\delta/2)\,\kappa\,|\F|,\qquad \kappa=\sqrt{\ell^2-k_0^2r^2\epsilon_{\max}} .
\label{eq:smmaxwell}
\end{equation}
In planar stacks, the same derivation yields ${\rm Im}\,k_z\ge\sin(\delta/2)(k_x^2-k_0^2\epsilon_{\max})^{1/2}$.

TE channels ($E_y$, $E_z$, or the TE Debye potential) obey $(r^a\psi')'=r^a(\ell^2/r^2-k_0^2\epsilon)\psi$. Choosing $\tau=\pi/2$ gives $d\F/dr=-r^a[|\psi'|^2+(\ell^2/r^2-k_0^2\epsilon')|\psi|^2]$, which leads to $d\F/d\ln r\le-2\kappa_{\rm TE}|\F|$ with $\kappa_{\rm TE}^2=\ell^2-k_0^2r^2\max\epsilon_d$. TE near fields therefore decay at least as fast as in the densest dielectric, regardless of optical loss. Integrating Eq.~(\ref{eq:smmaxwell}) from $r_{\rm in}$ to the turning radius $r_c=\ell/(k_0n_{\max})$, where $n_{\max}=\epsilon_{\max}^{1/2}$, gives a total decay exponent of at least $(2\ell/G_{\rm mat})\,J(\ln(r_c/r_{\rm in}))$, with $J(U)=\int_0^U(1-e^{-2s})^{1/2}ds\ge U-(1-\ln2)$.

\paragraph*{Numerical simulations testing Theorem 2$''$ and retarded flat stacks.} We first tested Theorem~2$''$ for cylinders and spheres by integrating exact Bessel and spherical-Bessel solutions layer by layer across 180 random stacks (\texttt{c15\_maxwell\_bound.py}) [Fig.~\ref{fig:maxwell}(b)]. The simulation set covers Ag at 633 and 365~nm and h$^{11}$BN at 1500~cm$^{-1}$, for both TM and TE polarizations, angular orders $m=3$--24, and radii spanning $0.02$--$0.1\lambda_0$ up to $30\times$ larger. The local inequality holds everywhere with a relative margin of at least $10^{-4}$. Integrated decays are at least $7\times$ the TM bound and at least $1.005\times$ the TE bound, confirming that the TE bound is essentially tight.

We next computed retarded TM Bloch waves in planar stacks using $\cos K\Lambda=\tfrac12{\rm tr}\,T$ with exact layer wavenumbers $k_{z,j}=(\epsilon_jk_0^2-k_x^2)^{1/2}$ (\texttt{c14\_planar\_retarded.py}) [Fig.~\ref{fig:maxwell}(a)]. Across four material sets and ten values of $k_x/k_0\in[1.5,100]$, we sampled 3000 random stacks per point (2--6 layers per period, thicknesses $0.01$--$1.5/k_x$). Table~\ref{tab:retarded} records the smallest ratio ${\rm Im}\,K/(|k_x|\sin(\delta/2))$ versus $\xi=k_x/(k_0\sqrt{\epsilon_{\max}})$. Below $\xi\approx1$, waves propagate in the dielectric layers and the evanescent bound does not apply. Above $\xi=1$, all exact values stay above Theorem~2$''$'s $\sqrt{1-\xi^{-2}}$ (smallest ratio 1.02), and finite-wavelength deviations vanish as $\xi^{-2}$.

To probe tightness, we ran differential evolution over two- and three-layer periods (\texttt{c14b\_planar\_tight.py}). The tightest structures are thin, nearly matched laminates [diamonds in Fig.~\ref{fig:maxwell}(a)]. At $\xi=2.5$, 3, 4.5, and 6.5, the minimum ratios are 0.936, 0.957, 0.981, and 0.991 for h$^{11}$BN, and 0.948, 0.965, 0.985, and 0.993 for Ag. All sit closely above the Theorem~2$''$ curve $\sqrt{1-\xi^{-2}}=0.917$, 0.943, 0.975, and 0.988, demonstrating that the retarded bound is nearly tight.

\begin{table}[ht]
\singlespacing
\caption{Smallest ratio of the exact retarded Bloch decay to the quasi-static bound (3000 random stacks per entry), listed as $\xi$: ratio, with $\xi=k_x/(k_0\sqrt{\epsilon_{\max}})$. Entries with $\xi<0.9$ are omitted.}
\label{tab:retarded}
\footnotesize
\begin{ruledtabular}
\begin{tabular}{lp{0.68\textwidth}}
material set & $\xi$: smallest ratio\\ \hline
Ag 633~nm, $\epsilon_d\le30$ & 1.1: 0.54; 1.5: 0.83; 2.2: 0.96; 3.7: 1.01; 7.3: 1.04; 18.3: 1.04\\
Ag 633~nm, $\epsilon_d\le11$ & 0.9: 0.55; 1.4: 0.88; 1.9: 0.96; 2.8: 1.02; 4.7: 1.06; 9.4: 1.08; 23.4: 1.10\\
Ag 365~nm, $\epsilon_d\le6$ & 1.2: 0.76; 1.6: 0.94; 2.4: 1.01; 3.3: 1.02; 4.9: 1.01; 8.2: 1.03; 16.3: 1.06; 40.8: 1.02\\
h$^{11}$BN ($\epsilon_t$), $\epsilon_d\le6$ & 1.2: 0.69; 1.6: 0.89; 2.4: 0.96; 3.3: 0.97; 4.9: 1.00; 8.2: 1.03; 16.3: 1.04; 40.8: 1.07\\
\end{tabular}
\end{ruledtabular}
\end{table}

\subsection*{S3B. Periodic microstructures and spiral laminates (Theorem 3)}
\paragraph*{Any microstructure (Theorem 3).} Radial wire media interchange $\epsilon_\theta$ and $\epsilon_r$. Because they break axial symmetry, they decay 25--40\% more slowly than Theorem~2 allows (Sec.~S8). Theorem~3 bounds every such structure.

Consider a two-dimensional lens (fields independent of $z$) made of one lossy material and lossless dielectrics with $N_s$-fold rotational symmetry, $\epsilon(r,\theta+2\pi/N_s)=\epsilon(r,\theta)$. It may vary arbitrarily with $r$ and contain any pattern within each angular period (fins, wires, spirals, checkerboards, or inclusions). Rotation by $\Lambda=2\pi/N_s$ commutes with the field equation, conserving $m$ modulo $N_s$. Every solution decomposes into Bloch classes $\Phi(r,\theta+\Lambda)=e^{im\Lambda}\Phi(r,\theta)$ with $|m|\le N_s/2$. For each class,
\begin{equation}
\F_\tau'\le-\frac{2\sin(\delta/2)\,\mu_m}{K(u)}\,|\F_\tau| ,\qquad \mu_m=\frac{N_s}{\pi}\sin\frac{\pi|m|}{N_s} ,\qquad K(u)^2=\langle|\epsilon|\rangle\langle|\epsilon|^{-1}\rangle ,
\label{eq:micro}
\end{equation}
where $\langle\cdot\rangle$ denotes the angular average on the circle $r=e^u$. For $|m|\ll N_s$, $\mu_m\to|m|$. By the Kantorovich inequality, $K\le K_c=(\sqrt c+1/\sqrt c)/2$ with $c=|\epsilon|_{\max}/|\epsilon|_{\min}$. In the fine-period limit ($|m|\ll N_s$), this sets the microstructure ceiling:
\begin{equation}
G\le G^*=G_{\rm mat}K_c=\frac{\sqrt c+1/\sqrt c}{2\sin(\delta/2)} .
\label{eq:gstar}
\end{equation}

\emph{Proof.} The identity of Theorem~2 holds for any $\epsilon(u,\theta)$. With $\mathcal{P}=\oint\Phi^*\epsilon\,\partial_u\Phi\,d\theta$ and $\tau=\pi-\delta/2$, it yields $\F_\tau'\le-\sin(\delta/2)(X+Y)$, where $X=\oint|\epsilon||\partial_u\Phi|^2d\theta$ and $Y=\oint|\epsilon||\partial_\theta\Phi|^2d\theta$. Cauchy--Schwarz gives $|\F_\tau|\le|\mathcal{P}|\le(XZ)^{1/2}$ with $Z=\oint|\epsilon||\Phi|^2d\theta$. Only the step $Y\ge m^2Z$ assumed $\Phi\propto e^{im\theta}$; here we replace it with a weighted Wirtinger inequality. Setting $w=|\epsilon|$ and $g(\theta)=\Phi(u,\theta)$, quasi-periodicity gives $(e^{im\Lambda}-1)g(\theta)=\int_\theta^{\theta+\Lambda}g'\,dt$, so
\begin{equation}
|e^{im\Lambda}-1|^2|g(\theta)|^2\le\int_\theta^{\theta+\Lambda}w|g'|^2dt\int_\theta^{\theta+\Lambda}\frac{dt}{w}=\frac{Y}{N_s}\,\Lambda\langle w^{-1}\rangle ,
\end{equation}
because $w|g'|^2$ is $\Lambda$-periodic. Multiplying by $w(\theta)$, integrating over one period, and using $|e^{im\Lambda}-1|=\Lambda\mu_m$ gives
\begin{equation}
Y\ \ge\ \frac{\mu_m^2}{K^2}\,Z .
\end{equation}
Hence $X+Y\ge2(XY)^{1/2}\ge2(\mu_m/K)(XZ)^{1/2}\ge2(\mu_m/K)|\F_\tau|$. $\square$

For lossless media and coarse patterns, the sharp version of this step is a classical result. The decay rate toward $r=0$ equals the H\"older exponent of the solution at the origin, which Piccinini and Spagnolo bounded below~\cite{PiccininiSpagnolo1972} and showed is attained by four alternating sectors. For half-filled fins with $\epsilon=1$ and $9$, the exact $m=1$ decay rates are 0.410, 0.558, 0.590, and 0.598 at $N_s=2$, 4, 8, and 16. Each lies above $\mu_m/K$ and converges toward $1/K=0.600$.

Physically, permittivity contrast pushes angular field variation into the low-$|\epsilon|$ gaps. Because the angular flux $w\,g'$ is continuous around the circle, the gradient concentrates where $|\epsilon|$ is small and costs little energy, while the amplitude is weighted by the high-$|\epsilon|$ regions. Equality holds when $w\,g'$ is constant along the circle (a series connection, as in radial fins) and the two phases occupy equal fractions (the Kantorovich extremum).

\paragraph*{Extensions of Theorem 3.} Theorem~3 extends directly to full Maxwell's equations. For TM fields ($\psi=H_z$), the governing equation $\nabla\cdot(\epsilon^{-1}\nabla\psi)+k_0^2\psi=0$ uses the reciprocal weight $|\epsilon|^{-1}$, which shares the same contrast factor $K$. Handling retardation as in Theorem~2$''$ gives $d\F/du\le-2\sin(\delta/2)\,\kappa_m|\F|$ with $\kappa_m=(\mu_m^2/K^2-k_0^2r^2\epsilon_{\max})^{1/2}$. By contrast, TE fields ($E_z$) carry unit gradient weight, so microstructure offers them no advantage ($G=1$). Exact retarded TM Bloch waves across 3000 random flat unit cells obey this bound (\texttt{c21\_tm\_retarded\_micro.py}).

The same steps apply to flat periodic lenses with arbitrary depth dependence $z$, giving ${\rm Im}\,k_z\ge\sin(\delta/2)\,\mu/K$ for each Bloch wave, where $\mu=(2/\Lambda_x)\sin(k_x\Lambda_x/2)$. In three dimensions, applying the inequality line by line along both transverse axes replaces $\mu^2/K^2$ by $\mu_x^2/K_x^2+\mu_y^2/K_y^2$ with $K_{x,y}\le K_c$, while uniform stacks have $K=1$ and recover Theorem~2. In effective-medium theory, the fine-period limit follows directly from the cell problem. For a Bloch wave $e^{i(ku+m\theta)}$ with average field $\langle\bm e\rangle=(k,m)\equiv\bm v$, we have $\bm v^*\epsilon_{\rm eff}\bm v=\langle\bm e^*\epsilon\bm e\rangle=-2i\,{\rm Im}\,k\,\langle\epsilon e_u\rangle$; combining the triangle and Cauchy--Schwarz inequalities with $|\langle e_\theta\rangle|^2\le\langle|\epsilon||e_\theta|^2\rangle\langle|\epsilon|^{-1}\rangle$ again yields ${\rm Im}\,k\ge|m|\sin(\delta/2)/K$.

\paragraph*{The bound is sharp: spiral laminates.} Consider equal parts of the lossy material and a dielectric ($\rho=|\epsilon_m|/\epsilon_d$) laminated at an angle $a$ to the radius. Straight in $(u,\theta)$, these layers form an $N_s$-armed logarithmic spiral in the lens plane. Similar oblique and vortex laminates have been studied for image rotation and transfer~\cite{Wang2011oblique,Dong2013} and for aligning hyperbolic asymptotes~\cite{Shen2020}.

The laminate has permittivities $\epsilon_n=2\epsilon_m\epsilon_d/(\epsilon_m+\epsilon_d)$ across and $\epsilon_t=(\epsilon_m+\epsilon_d)/2$ along the layers. A Bloch wave $e^{i(ku+m\theta)}$ therefore satisfies $k_n=\pm\sigma k_t$, where $\sigma=(\epsilon_m+\epsilon_d)/[2(-\epsilon_m\epsilon_d)^{1/2}]=\sigma_r+i\sigma_i$,
\begin{equation}
\sigma_r=\frac{(1-\rho)\cos(\delta/2)}{2\sqrt\rho},\qquad \sigma_i=\frac{(1+\rho)\sin(\delta/2)}{2\sqrt\rho}=K_c\sin(\delta/2) .
\end{equation}
With $t=\tan a$, the outgoing root is $k/m=(\sigma-t)/(1+\sigma t)$, giving
\begin{equation}
{\rm Im}\frac{k}{m}=\frac{\sigma_i(1+t^2)}{(1+\sigma_rt)^2+\sigma_i^2t^2}=\frac{\sigma_i}{R(t)} ,
\end{equation}
where $R(t)$ is the Rayleigh quotient of $\left(\begin{smallmatrix}1&\sigma_r\\ \sigma_r&|\sigma|^2\end{smallmatrix}\right)$ at $(1,t)$. Its determinant is $\sigma_i^2$, and the identity $(1-K_c^2)(|\sigma|^2-K_c^2)=\sigma_r^2$ shows that its largest eigenvalue equals $K_c^2$. Thus $\min_t{\rm Im}(k/m)=\sigma_i/K_c^2=\sin(\delta/2)/K_c$, attaining $G=G^*$ exactly when
\begin{equation}
\tan a=\frac{1-\rho}{2\sqrt\rho\,\cos(\delta/2)} .
\end{equation}
This optimum holds at every loss angle and contrast, verified to $10^{-15}$ over $10^5$ pairs (\texttt{c19\_spiral\_exact.py}).

Without loss, $\sigma$ is real: one resonance cone of the hyperbolic laminate points radially and carries the angular pattern outward unchanged. Loss turns this canalization directly into the exact bound. The family smoothly interpolates between loss-matched concentric rings ($\rho=1$, $a=0$, $K_c=1$) and purely contrast-driven radial fins ($\delta=\pi$, $a=90^\circ$, $G=K_c$ for both windings), which form the dielectric analogue of wire-medium endoscopes.

At intermediate contrast and loss, the optimum becomes chiral. Reversing $m\to -m$ sends $a\to -a$, causing the opposite winding to decay faster ($G=0.83\,G_{\rm mat}$ for Ag/air). For a complete unknown image needing both $\pm m$, the weaker winding obeys $\min(G_+(a),G_-(a))=(\cos^2 a+|\sigma|^2\sin^2 a-2|\sigma_r\sin a\cos a|)/\sigma_i\le\max(1,|\sigma|^2)/\sigma_i$. Tilting thus penalizes the weaker handedness, selecting either concentric rings ($a=0$ when $|\sigma|\le 1$) or radial fins ($a=90^\circ$ when $|\sigma|>1$, giving $G=1.81\,G_{\rm mat}$ for Ag/air, confirmed across hierarchical laminates of ranks 1--3).

Representative material numbers clarify the available headroom. For Ag and air at 633~nm, $c=18.3$ and $K_c=2.26$, giving a fine-period spiral limit $G^*=172$ at $a=63.7^\circ$, while Theorems~4 and 5 below allow up to $G_c=G_{\rm mat}K_{\rm PS}=260$ for arbitrary geometry. For h$^{11}$BN at 1500~cm$^{-1}$, $K_c=1.29$ ($G^*=151$) with air, $1.21$ ($G^*=141$) with Ge, and only $1.008$ with ZnSe. When more than one dielectric is used, Eq.~(\ref{eq:gstar}) still holds but need not be sharp. For h$^{11}$BN, Ge, and air ($K_c=2.13$), our best non-chiral laminate reaches $1.56\,G_{\rm mat}=182$ for both windings by alternating h$^{11}$BN rings (32\%) with anisotropic spacers built from equal-part radial Ge/air fins.

\begin{figure*}[t]
\includegraphics[width=\textwidth]{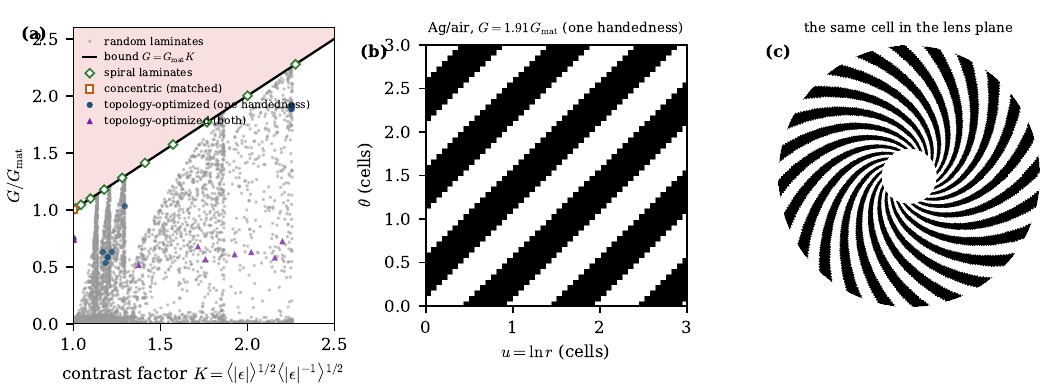}
\caption{Any microstructure (Theorem 3). (a) Gain relative to $G_{\rm mat}$ versus the contrast factor $K$ of the structure: random hierarchical laminates of five material pairs (grey; effective medium), spiral laminates (diamonds, on the bound), the matched concentric laminate (square), and topology-optimized pixel cells (exact Bloch waves; circles: one winding, triangles: both). The shaded region, $G>G_{\rm mat}K$, is forbidden. (b) Best Ag/air cell found from random pixels, tiled $3\times3$ in $(u,\theta)$: oblique stripes. (c) The same pattern in the lens plane, $x+iy=e^{u+i\theta}$: logarithmic spiral arms.}
\label{fig:smmicro}
\end{figure*}

\paragraph*{Numerical simulations testing Theorem 3.} We first tested effective-medium theory across $1.6\times10^5$ hierarchical laminates of ranks 1 to 3, with arbitrary angles, two or three constituents, and seven material sets (\texttt{c16\_microstructure\_emt.py}, \texttt{c16b}). Five material sets are plotted in Fig.~\ref{fig:smmicro}(a), and a 6,000-point sample appears in Fig.~3(b) of the main text. Every structure satisfies $G/(G_{\rm mat}K)\le0.9999$, with spiral laminates sitting closest to the boundary.

Next, we computed exact Bloch waves of 6000 pixelated $(u,\theta)$ unit cells (\texttt{c17\_bloch\_grid.py}). We discretized Laplace's equation conservatively and solved the Dirichlet-to-Neumann quadratic eigenproblem for $z=e^{ik\Lambda_u}$. The library pairs Ag (633 and 365~nm), tenfold-loss Ag, and h$^{11}$BN with air, glass, ZnSe, TiO$_2$, Si, and Ge in random pixels, stripes, and fins across $m\Lambda=0.2$--2.5.

In every cell, the slowest Bloch wave obeys Eq.~(\ref{eq:micro}) with finite-period $\mu_m$, yielding a minimum ratio of 1.12. Under mesh refinement, pixelated Ag/air spirals converge smoothly toward $G^*$, reaching $0.96$, $0.98$, and $0.99\,G^*$ on $32^2$, $64^2$, and $128^2$ grids at $m\Lambda=0.1$. Bottom-up topology optimization from random starts (\texttt{c18}, \texttt{c20}) is detailed in Sec.~S8.

\subsection*{S3C. Arbitrary geometries and information capacity (Theorems 4--6)}
\paragraph*{Any geometry, all channels together (Theorem 4).} Theorem~3 requires rotational symmetry and bounds one Bloch class at a time. Its ceiling $G^*$ also fails for coarse patterns, where $\mu_m<|m|$ lets single channels exceed $G^*$: Ag/air sectors with $N_s=16$ give $G=2.82\,G_{\rm mat}$ at $m=7$ and $3.18\,G_{\rm mat}$ at the zone edge, above $G^*=2.26\,G_{\rm mat}$. Without symmetry, angular orders mix and we must bound the entire subspace of transmitted patterns.

Let $\epsilon(u,\theta)$ be arbitrary on the annulus $u_{\rm in}<u<u_{\rm out}$ ($u_{\rm in,out}=\ln r_{\rm in,out}$), with $0\le\arg\epsilon\le\pi-\delta$ and $|\epsilon|_{\max}/|\epsilon|_{\min}\le c$. Take $k$ solutions with zero net flux, $\oint\epsilon\,\partial_u\Phi_j\,d\theta=0$ (a $u$-independent condition), and form the Hermitian matrix
\begin{equation}
F_{ij}(u)=\frac{1}{2i}\oint\Big[e^{-i\tau}\Phi_i^*\epsilon\,\partial_u\Phi_j-e^{i\tau}(\epsilon\,\partial_u\Phi_i)^*\Phi_j\Big]d\theta ,\qquad\tau=\pi-\delta/2 ,
\end{equation}
so that $\bm a^\dagger\bm F\bm a=\F_\tau[\sum_ja_j\Phi_j]$. If $\bm F(u_{\rm out})>0$ (outgoing waves), then
\begin{equation}
\frac{\det\bm F(u_{\rm out})}{\det\bm F(u_{\rm in})}\le\exp\Big[-2s_0\!\int_{u_{\rm in}}^{u_{\rm out}}\sum_{j=1}^k\sqrt{\nu_j(u)}\,du\Big]\le M^{-2s_0\,\alpha(c)\sum_{j=1}^k\lceil j/2\rceil},\qquad \alpha(c)=\frac{4}{\pi}\arctan\frac{1}{\sqrt c} ,
\label{eq:detbound}
\end{equation}
where $s_0=\sin(\delta/2)$ and $0<\nu_1\le\nu_2\le\dots$ are the nonzero eigenvalues of $-(wg')'=\nu wg$ on the circle with weight $w=|\epsilon(u,\cdot)|$.

\noindent\emph{Proof.} By Theorem~2, $-\F_\tau'\ge s_0(X+Y)$ holds for any linear combination, where $X=\oint w|\partial_u\Phi|^2d\theta$ and $Y=\oint w|\partial_\theta\Phi|^2d\theta$. Hence $\bm F$ is non-increasing as a quadratic form, so $\bm F(u)\ge\bm F(u_{\rm out})>0$. Zero net flux allows subtracting the $w$-weighted angular mean $\bar g$ inside $\F_\tau$. Applying Cauchy--Schwarz gives $\F_\tau\le(X\tilde Z)^{1/2}$ with $\tilde Z=\oint w|\Phi-\bar g|^2d\theta$, and AM--GM yields $-\F_\tau'\ge2s_0(Y/\tilde Z)^{1/2}\F_\tau$.

At fixed $u$, the map $\bm a\mapsto\Phi_{\bm a}-\bar g_{\bm a}$ must be injective, because otherwise $\F_\tau=0$ for some $\bm a\neq0$, contradicting $\bm F>0$. Its range is therefore a $k$-dimensional mean-free subspace. The min--max principle bounds the $j$-th eigenvalue of the pencil $(-\bm F',\bm F)$ below by $2s_0\sqrt{\nu_j(u)}$. Summing over $j\le k$ gives $(\ln\det\bm F)'={\rm tr}(\bm F^{-1}\bm F')\le-2s_0\sum_{j\le k}\sqrt{\nu_j}$.

To bound the eigenvalues $\nu_j$, invoke the periodic Sturm--Liouville oscillation theorem: the eigenfunctions of $\nu_{2n-1}$ and $\nu_{2n}$ have $2n$ zeros on the circle. At least one nodal arc has length $\ell\le\pi/n$, on which the eigenfunction is a first Dirichlet mode. Rescaling this arc to length $\pi$ multiplies $\nu$ by $(\ell/\pi)^2\le n^{-2}$. Reflecting the weight evenly and the eigenfunction oddly at both endpoints creates a $2\pi$-periodic mode with continuous $g$ and $wg'$, even when the endpoint fluxes differ. The resulting field $r^{\sqrt\lambda}g(\theta)$ solves $\nabla\cdot(w\nabla\Phi)=0$ with contrast at most $c$. By Piccinini and Spagnolo~\cite{PiccininiSpagnolo1972}, its H\"older exponent at the origin is at least $\alpha(c)$, giving $\sqrt{\nu_{2n-1}},\sqrt{\nu_{2n}}\ge n\,\alpha(c)$. $\square$

\begin{figure}[t]
\includegraphics[width=0.62\columnwidth]{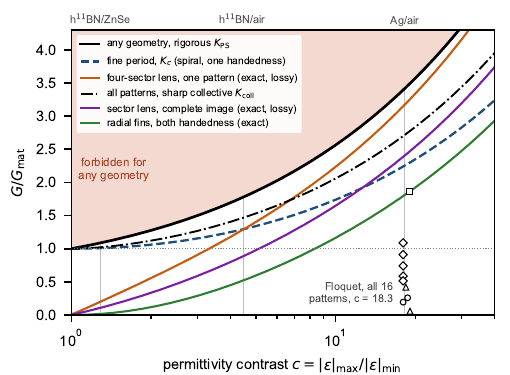}
\caption{How far permittivity contrast can raise $G$. Black: $K_{\rm PS}(c)$, Theorem~4, valid for any two-dimensional geometry (shaded: forbidden). Dashed: $K_c$, Theorem~3, fine microstructure, reached by spiral laminates for one winding. Orange: one pattern of the four-sector lens (exact, lossy), which approaches $K_{\rm PS}$ at large contrast. Dash-dotted: $K_{\rm coll}$, Eq.~(\ref{eq:kcoll}), conjectured sharp for complete images. Purple: sector lens patterned at the resolution scale, complete image (exact, lossy, first band). Green: radial fins, both windings (exact). Symbols: collective $G$ of the 16 slowest patterns of Floquet calculations at $c=18.3$ (squares fins, diamonds spirals, circles random cells, triangles sectors and rings). Loss angle of Ag at 633~nm.}
\label{fig:anygeom}
\end{figure}

\noindent\emph{Sharpness.} At $c=1$, $\alpha=1$ and the homogenized matched laminate saturates Eq.~(\ref{eq:detbound}) channel by channel. For a single pattern, four alternating quadrants saturate the bound on $\nu_1$ exactly: matching $g$ and $wg'$ yields $\sin(\sqrt{\nu_1}\,\pi/2)=2\sqrt c/(1+c)=\sin[2\arctan(c^{-1/2})]$. In the lossy case ($\epsilon_m=-c\,e^{-i\delta}$, $\epsilon_d=1$), the same four-sector lens supports a slowest pattern $r^qg(\theta)$ with $\sin(q\pi/2)=2(\epsilon_m\epsilon_d)^{1/2}/(\epsilon_m+\epsilon_d)$. Its best pattern reaches 0.93, 0.97, and 0.999 of $G_{\rm mat}/\alpha(c)$ at $c=18.3$, 40, and $10^3$ (Fig.~\ref{fig:anygeom}).

\paragraph*{Information capacity of any passive imager (Theorem 5).} Let $T_1\ge T_2\ge\dots$ denote the flux transmissions of a passive imager's optimal patterns, defined as the eigenvalues of $\bm F_{\rm in}^{-1/2}\bm F_{\rm out}\bm F_{\rm in}^{-1/2}$. Without mode mixing, $\bm F$ is diagonal in $m$ within uniform leads, and Sec.~S5 converts flux to power channel by channel with $C=\max_mC_m$.

When channels mix, the output flux in the input basis becomes $H^\dagger D_{\rm out}H$, where $H$ is the transfer matrix and $D_{\rm out}$ is the diagonal output flux form. Because $H$ is dense, we bound the end conversion directly on quadratic forms. In uniform lossless quasi-static dielectric leads, let $a$ and $b$ be the outward-decaying and outward-growing amplitudes at the inner circle, and let $y=Ha$ be the outgoing trace at the outer circle. Defining $W_{\rm in/out}=\epsilon_{\rm in/out}\,{\rm diag}(|m|)$ on nonzero orders and completing the square yields $\F_{\rm in}=\|a\|^2_{W_{\rm in}}/s_0-s_0\|b-i\cot\tau\,a\|^2_{W_{\rm in}}\le\|a\|^2_{W_{\rm in}}/s_0$ and $\F_{\rm out}=s_0\|y\|^2_{W_{\rm out}}$.

Consequently, the squared singular values of $W_{\rm out}^{1/2}HW_{\rm in}^{-1/2}$ satisfy Eq.~(\ref{eq:prodbound}) below with $C=C_{\rm mix}=s_0^{-2}=G_{\rm mat}^2$ under arbitrary mode mixing. Translating these trace norms into signal-to-noise ratios introduces source-cost and receiver-noise factors determined by the specific source and detector.

Applying Eq.~(\ref{eq:detbound}) to the best $k$ patterns gives, for every $k$,
\begin{equation}
\prod_{j=1}^kT_j\le C^k\,M^{-\frac{2}{G_c}\sum_{j=1}^k\lceil j/2\rceil},\qquad G_c=\frac{G_{\rm mat}}{\alpha(c)}=G_{\rm mat}K_{\rm PS}(c),\qquad K_{\rm PS}=\frac{\pi}{4\arctan c^{-1/2}} .
\label{eq:prodbound}
\end{equation}
The sequence $x_j=\ln T_j$ is weakly submajorized by $y_j=\ln C-(2\ln M/G_c)\lceil j/2\rceil$. Because $x\mapsto\log_2(1+Se^x)$ is convex and increasing, the Tomi\'c--Weyl (Karamata) inequality yields, for coherent Gaussian readout at input-referred signal-to-noise ratio $S$,
\begin{equation}
I=\sum_j\log_2(1+ST_j)\ \le\ \sum_{m\neq0}\log_2\!\left(1+CS\,M^{-2|m|/G_c}\right) .
\label{eq:capbound}
\end{equation}

No passive two-dimensional imager, regardless of geometry or mode mixing, carries more information than an ideal axisymmetric lens with figure of merit $G_c$ (evaluated in Sec.~S9). The main text's one-bit threshold corresponds to unit output signal-to-noise ratio under coherent Gaussian readout. Under a total exposure budget $\sum_j S_j$, the water-filling capacity $\max\sum_j\log_2(1+S_je^{x_j})$ stays symmetric, convex, and increasing in $x_j$, so the same submajorization applies.

Notice that the product bound limits how many independent patterns can be detected. Claiming resolution for an unknown object still requires specifying its signal band and bounding the smallest singular value on that band after normalizing for source cost and detector noise.

Three consequences follow immediately. First, $K_{\rm PS}\ge K_c$ with equality at $c=1$, and for nearly matched media $K_{\rm PS}\simeq1+(c-1)/\pi$. Second, mode mixing can redistribute transmission across patterns without adding information. By the geometric mean, the detectable pattern count obeys $k\ln M\le2G_c\ln(CS)$, twice the axisymmetric limit if a lens could equalize decay rates, though none of our computed designs achieves this. Third, Theorem~3 remains sharper for fine microstructure ($K\le K_c\le K_{\rm PS}$), where spiral laminates saturate it for one winding.

\paragraph*{What contrast can and cannot do.} Within each constituent, the angular equation is $g''+\nu g=0$. The local angular wavenumber is therefore identical in every phase, so permittivity contrast acts solely through the continuity of $wg'$ at interfaces. Three distinct regimes emerge.

For detail coarser than the angular period, homogenization yields $\sqrt{\nu_j}\to\lceil j/2\rceil/K$ with $K\le K_c$ (Theorem~3). Near the Brillouin zone edge ($|m|\approx N_s/2$), one mode of each $\pm m$ pair approaches $\alpha(c)$ while its partner is strongly suppressed; Floquet calculations of the Ag/air four-sector lens give $G=3.18\,G_{\rm mat}$ for one mode and $0.01\,G_{\rm mat}$ for the other. For detail finer than the period, the eigenvalues revert to the uniform Weyl law $\sqrt{\nu_j}\to\lceil j/2\rceil$, and contrast provides no benefit.

An azimuthally structured lens must therefore be patterned at the target resolution on its inner surface, requiring roughly 7-nm fins for 14-nm detail, whereas a concentric laminate needs no angular patterning. For nearly matched constituents, no 2D geometry exceeds $G_{\rm mat}$ by more than $K_{\rm PS}-1$, leaving under 9\% headroom for h$^{11}$BN/ZnSe ($c=1.29$, $G_c=126$). The finite-period laminate of Sec.~S11 (fitted $G\approx60$) lies well below this ceiling.

\paragraph*{The sharp constant for each Bloch class.} Theorem~3 ($\sqrt\nu\ge\mu_m/K$) and the Piccinini--Spagnolo limit are two endpoints of a single formula. For an $N_s$-fold medium of weight ratio $c$, the lowest eigenvalue in Bloch class $m$ obeys
\begin{equation}
\sqrt{\nu_m}\ \ge\ \frac{N_s}{\pi}\arcsin\!\left(\frac{\sin(\pi|m|/N_s)}{K_c}\right),\qquad K_c=\frac{\sqrt c+1/\sqrt c}{2},
\label{eq:perclass}
\end{equation}
with equality for two equal sectors of weight $1$ and $c$. This formula reduces to $|m|/K_c$ when $|m|\ll N_s$ (Theorem~3) and to $(N_s/2)\,\alpha(c)$ at the zone edge $|m|=N_s/2$ (Piccinini--Spagnolo).

Inside each layer, the angular wavenumber is $k=\sqrt\nu$, and $(g,wg'/k)$ advances via $D_wR(k\ell)D_w^{-1}$, where $R$ is a rotation and $D_w={\rm diag}(1,w)$. In the hyperbolic plane, this acts as a rotation by $2k\ell$ about $i/w$ along a geodesic segment of length $\ln c$. The Bloch condition reads $\tfrac12{\rm tr}\,T(k)=\cos(m\Lambda)$. Because $\tfrac12{\rm tr}\,T$ falls from 1 across the first band, minimizing $\tfrac12{\rm tr}\,T$ at fixed $k$ finds the lowest eigenvalue.

For any two-layer cell, $\tfrac12{\rm tr}\,T=\tfrac12[(1-b)\cos k(\ell_1-\ell_2)+(1+b)\cos k\Lambda]$ with $b=\cosh\ln(w_1/w_2)\le(c+1/c)/2$. Its minimum occurs at equal widths $\ell_1=\ell_2$ and maximum contrast $b$, where it equals $1-2K_c^2\sin^2(k\Lambda/2)$, proving Eq.~(\ref{eq:perclass}) for all two-layer cells. For cells with more layers, Eq.~(\ref{eq:perclass}) remains a conjecture backed by numerical optimization (\texttt{c26\_collective.py}). We tested random 2--14 layer cells with two-valued or continuous weights at $c=1.3$, 5.8, and 18.3 across six Bloch phases. Refined by Nelder--Mead, none drops below Eq.~(\ref{eq:perclass}) (minimum ratio 1.0000), and all converge to two equal sectors.

\paragraph*{The sharp collective constant.} Equation~(\ref{eq:perclass}) also governs how much contrast can aid a complete image. Filling the first band of an $N_s$-fold medium, $\sum_j\sqrt{\nu_j}$ is minimized by the two-sector cell. In the many-channel limit,
\begin{equation}
\frac{\sum_{j\le k}\sqrt{\nu_j}}{\sum_{j\le k}\lceil j/2\rceil}\ \to\ \frac{1}{K_{\rm coll}},\qquad \frac{1}{K_{\rm coll}(c)}=\frac{8}{\pi^2}\int_0^{\pi/2}\arcsin\!\left(\frac{\sin x}{K_c}\right)dx ,
\label{eq:kcoll}
\end{equation}
where $K_c\le K_{\rm coll}\le K_{\rm PS}$, giving $K_{\rm coll}=1.022$, 1.468, and 2.719 at $c=1.29$, 4.48, and 18.3. Asymmetric random profiles ($c=1.3$, 5.8, 18.3; $k=8$, 16, 32) remain far above the two-sector family, which approaches Eq.~(\ref{eq:kcoll}) from above (0.383, 0.376, and 0.372 versus $1/K_{\rm coll}=0.368$ at $c=18.3$). While $K_{\rm PS}$ is sharp for one pattern (four quadrants), $K_{\rm coll}$ is the large-band limit for repeated equal sectors. At the zone edge, one mode's gain comes at the expense of its partner: in four lossless sectors, the two rates of the $m=\pm1$ pair sum to 2.

In the lossy case, an Ag/air sector lens patterned at the resolution scale reaches $2.41\,G_{\rm mat}$ in the geometric mean of $G$ across the first Bloch band (exact dispersion, $N_s=8$--128). At the zone edge, where $+m$ and $-m$ share a Bloch class, this metric counts one root; recovering both edge patterns is set by the smaller singular value. This collective figure exceeds radial fins ($1.81$) and the one-handed spiral ($K_c=2.26$), while staying below $K_{\rm coll}=2.72$ and $K_{\rm PS}=3.42$ (Fig.~\ref{fig:anygeom}).

\paragraph*{Retardation without symmetry (extension of Theorem 4).} For TM fields, the proof repeats with weight $w=|\epsilon|^{-1}$ and rotation $\tau=\delta/2$ applied to $\epsilon^{-1}$ (Theorem~2$''$). Retardation adds at most $k_0^2r^2\epsilon_{\max}\oint w|H_z|^2$, giving $-\bm a^\dagger\bm F'\bm a\ge s_0(X+Y-k_0^2r^2\epsilon_{\max}Z)$. Two cases arise depending on symmetry.

When the lens retains any rotational symmetry ($N_s\ge2$, or periodic flat lenses), every Bloch class $m\not\equiv0$ automatically satisfies $\oint H\,d\theta=\oint\epsilon^{-1}\partial_uH\,d\theta=0$. Wherever $\nu^{(m)}_1>k_0^2r^2\epsilon_{\max}$, $\bm F$ is non-increasing and Theorem~4 gives $d\ln\det\bm F/du\le-2s_0\sum_j(\nu^{(m)}_j-k_0^2r^2\epsilon_{\max})^{1/2}$, using Eq.~(\ref{eq:perclass}) for $\nu^{(m)}_j$.

Without symmetry, the angular mean is no longer conserved, so one channel (the mean, carrying no subwavelength detail) escapes the bound. Monotonicity also becomes an explicit assumption because passive reflections can make $\bm F$ increase locally. In a transparent planar layer, for example, $H=e^{ik_zz}+be^{-ik_zz}$ ($0<b<1$) carries outward power yet has $\F'(0)=4bk_z^2\sin\tau/\epsilon>0$.

Wherever the $k$-pattern subspace is evanescent and $\bm F$ is non-increasing, the full spectrum $\bar\nu_0=0\le\bar\nu_1\le\dots$ yields $d\ln\det\bm F/du\le-2s_0\sum_{j=1}^{k}(\bar\nu_{j-1}-k_0^2r^2\epsilon_{\max})_+^{1/2}$. This is Theorem~4 shifted by one channel and softened near each turning point. We tested exact retarded Floquet waves across 30 asymmetric flat cells, including random blocks, matched and Ag/air layers, fins, and checkerboards at $k_0=0.05$--0.6 per inverse period (\texttt{c28\_retarded\_anygeom.py}, \texttt{c28b}) [Fig.~\ref{fig:maxwell}(c)]. Every cell satisfies this shifted bound even when the mean propagates, with a tightest ratio of 1.06 for matched layers.

\paragraph*{Numerical simulations testing Theorems 4 and 5.} We verified the angular eigenvalue bound using linear finite elements on 720 nodes across 1200 random profiles $w(\theta)\in[1,c]$ with 2--24 sectors (\texttt{c24\_ps\_constant.py}). Across both two-valued and continuous weights at $c=1.3$, 5.8, and 18.3, we obtain $\min_j\sqrt{\nu_j}/(\lceil j/2\rceil\alpha)=1.010$, 1.022, and 1.035, while four quadrants hit 1.0000 exactly.

To test bulk decay without symmetry, we computed Floquet multipliers for Ag/air structures arbitrary in $\theta$ using bilinear elements on 256 angular nodes and the one-period Schur complement (\texttt{c23\_floquet\_capacity.py}). The test library includes sectors, fins, rings, spirals tilted 30--$80^\circ$, and random 2D blocks. For the $k\le16$ slowest patterns, $\sum_j\gamma_j\ge s_0\langle\sum_j\sqrt{\nu_j}\rangle_u$ holds in every case, with a minimum ratio of 1.077 for four sectors.

The collective $G$ of 16 patterns [symbols in Fig.~\ref{fig:anygeom}] reaches $1.86\,G_{\rm mat}$ for fins, at most $1.09\,G_{\rm mat}$ for spirals, and at most $0.39\,G_{\rm mat}$ for random cells, all well below $K_{\rm PS}G_{\rm mat}=3.42\,G_{\rm mat}$. End-to-end finite-element calculations through finite annuli ($M=4$) also obey Eq.~(\ref{eq:prodbound}) across all 17 tested geometries, with margins set by the end constants at this small magnification (\texttt{c25\_endtoend\_fe.py}).

\paragraph*{Three dimensions (Theorem 6).} Theorem~4 extends directly from the circle to the sphere $S^2$. For any 3D passive structure, forming $\bm F$ from $\F_\tau=r\oint{\rm Im}(e^{-i\tau}\Phi^*\epsilon\,\partial_u\Phi)\,d\Omega$ over $k$ zero-net-flux solutions yields
\begin{equation}
\frac{d\ln\det\bm F}{du}\le-2s_0\sum_{j=1}^k\sqrt{\nu_j},\qquad \nu_j\ge\frac{\nu_j^{0}}{c},
\label{eq:threeD}
\end{equation}
where $\nu_j$ are the nonzero eigenvalues of $-\nabla_\Omega\cdot(w\nabla_\Omega g)=\nu wg$ on $S^2$ ($w=|\epsilon|$) and $\nu_j^0=l(l+1)$ (with multiplicity $2l+1$) are the uniform-sphere eigenvalues. Steps (i)--(iii) follow Theorem~4 directly. For the eigenvalue bound, $\oint w|\nabla_\Omega g|^2\ge w_{\min}\oint|\nabla_\Omega g|^2$ and $\min_a\oint w|g-a|^2\le w_{\max}\oint|g-\bar g|^2$ ensure that every eigenvalue is at least $1/c$ of its uniform value.

In free space, $\F_\tau$ of multipole $l$ falls as $M^{-(2l+1)}$ against the bound $M^{-2\sqrt{l(l+1)}}$, and the capacity limit becomes $\sum_{l\ge1}(2l+1)\log_2[1+CS\,M^{-2\sqrt{l(l+1)}/(G_{\rm mat}\sqrt c)}]$. In three dimensions, contrast therefore raises $G$ by at most $\sqrt c$, and gives no gain for matched constituents. We tested exact modes of 40 random conical lenses made of Ag with air or matched dielectric across latitude bands and all azimuthal orders (\texttt{c27\_3d\_cones.py}) [Fig.~\ref{fig:maxwell}(c)]. Every lens obeys Eq.~(\ref{eq:threeD}), with minimum ratios of 1.89 using exact $\nu_j$ and 3.42 using $\nu_j^0/c$. The sharp 3D analogue of $\alpha(c)$ remains open, bounded above by $\sqrt c$.

\subsection*{S3D. Anisotropic crystals (Theorem 7)}
\paragraph*{Anisotropic crystals (Theorem 7).} Consider crystals whose permittivity has real principal axes in the lens plane, $\epsilon=R\,{\rm diag}(\epsilon_1,\epsilon_2)R^T$, with a spatially varying real rotation $R(u,\theta)$. This includes every orthorhombic or higher-symmetry crystal with one principal axis normal to the lens plane, such as hBN (in-plane optic axis) and $\alpha$-MoO$_3$. Let every principal value satisfy $0\le\arg\epsilon_k\le\pi-\delta$, write $a_k=|\epsilon_k|$ and $A=R\,{\rm diag}(a_1,a_2)R^T$, and let $L=a_{\max}/a_{\min}$ be the principal modulus ratio. For $k$ zero-net-flux solutions,
\begin{equation}
\frac{d\ln\det\bm F}{du}\le-2s_0\sum_{j=1}^k\sqrt{\nu_j},\qquad -(s\,g')'=\nu\,t\,g,\qquad s=\frac{\det A}{{\rm tr}\,A},\quad t={\rm tr}\,A ,
\label{eq:crystalnu}
\end{equation}
reducing to $s=t=|\epsilon|$ for isotropic constituents. Because $s$ and $t$ are rotation invariants, any arrangement of a single crystal (grains, rings, spirals, or a single flake) has $s/t=L/(1+L)^2$ everywhere, $\sqrt{\nu_j}=\lceil j/2\rceil/(\sqrt L+1/\sqrt L)$, and
\begin{equation}
G\ \le\ G_{\rm cr}=G_{\rm mat}\Big(\sqrt L+\frac{1}{\sqrt L}\Big),\qquad G_{\rm mat}=\frac{1}{\sin(\delta/2)} ,
\label{eq:crystal}
\end{equation}
with $\delta$ set by the crystal's two principal values. When other constituents are added, $\nu_j\ge\lceil j/2\rceil^2(\min s/\max t)$, and Theorem~5 holds with $G_c$ replaced by $G_{\rm cr}$.

\emph{Proof.} Theorem~2's identity holds with $|\epsilon||\nabla\Phi|^2$ replaced by $\bm v^*\epsilon\,\bm v$, where $\bm v=(\partial_u\Phi,\partial_\theta\Phi)$. Writing $\bm\eta=R^T\bm v$ gives $-{\rm Im}(e^{-i\tau}\bm v^*\epsilon\,\bm v)=\sum_ka_k\sin(\tau-\arg\epsilon_k)|\eta_k|^2\ge s_0\sum_ka_k|\eta_k|^2$. To control the cross terms of a rotated tensor, we use the pointwise inequality
\begin{equation}
\sum_ka_k|\eta_k|^2\ \ge\ \frac{|(\epsilon\bm v)_u|^2}{a_1+a_2}+\frac{a_1a_2}{a_1+a_2}\,|v_\theta|^2 .
\label{eq:crystallemma}
\end{equation}
Let $(c,s')$ be the first row of $R$ ($c,s'\ge0$ by sign choice) and set $x=|\eta_1|$, $y=|\eta_2|$. Regardless of phases, $|(\epsilon\bm v)_u|\le ca_1x+s'a_2y$ and $|v_\theta|\le s'x+cy$, so $(a_1+a_2)$ times the right-hand side is at most $(c^2a_1+s'^2a_2)(a_1x^2+a_2y^2)+4cs'a_1a_2xy$. Applying AM--GM twice, $a_1x^2+a_2y^2\ge2\sqrt{a_1a_2}\,xy$ and $s'^2a_1+c^2a_2\ge2cs'\sqrt{a_1a_2}$, yields $4cs'a_1a_2xy\le(s'^2a_1+c^2a_2)(a_1x^2+a_2y^2)$, proving Eq.~(\ref{eq:crystallemma}). Steps (ii)--(iii) of Theorem~4 then proceed with $|\F_\tau|\le(\oint|(\epsilon\bm v)_u|^2/t)^{1/2}(\oint t|\Phi-\bar g|^2)^{1/2}$ ($\bar g$ the $t$-weighted mean) and $\oint s|\partial_\theta\Phi|^2\ge\nu\oint t|\Phi-\bar g|^2$. $\square$

\begin{figure}[t]
\includegraphics[width=0.62\columnwidth]{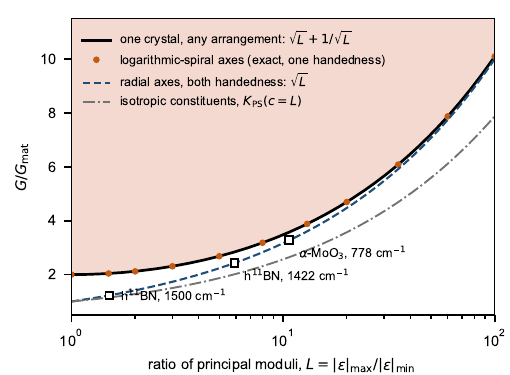}
\caption{How far crystalline anisotropy can raise $G$ (Theorem 7). Black: $G_{\rm cr}/G_{\rm mat}=\sqrt L+1/\sqrt L$, any arrangement of one crystal with principal moduli in the ratio $L$ (shaded: forbidden). Dots: optimal logarithmic-spiral orientation, exact (one winding). Dashed: radial orientation, both windings, $\sqrt L$. Dash-dotted, for comparison: $K_{\rm PS}(c)$ with $c=L$, any geometry of isotropic constituents (Theorem 4). Squares: h$^{11}$BN with the optic axis in the plane (1500 and 1422~cm$^{-1}$) and $\alpha$-MoO$_3$ in the plane of its layers (778~cm$^{-1}$), radial orientation, exact.}
\label{fig:crystal}
\end{figure}

\emph{Sharpness and orientation.} Consider a homogeneous crystal whose principal axes make a fixed angle $\psi$ with the radius (logarithmic spirals). Its channels $e^{\lambda u+im\theta}$ satisfy $\epsilon_{uu}\lambda^2+2im\epsilon_{u\theta}\lambda-m^2\epsilon_{\theta\theta}=0$. At the optimal $\psi$, the slowest channel reaches Eq.~(\ref{eq:crystal}) to first order in loss (Fig.~\ref{fig:crystal}). For $L=1$ and $\psi=45^\circ$ ($\epsilon_1=-e^{-i\delta}$, $\epsilon_2=1$), the roots are $-m\tan(\delta/4)$ and $m\cot(\delta/4)$, giving $G=\cot(\delta/4)=2G_{\rm mat}\cos^2(\delta/4)$. For $L=1.5$, 4, 10, and 100, the optimum equals $(\sqrt L+1/\sqrt L)\,G_{\rm mat}$ to four digits at $\tan^2\psi=|\epsilon_+|/|\epsilon_-|$ ($\psi$ measured from the negative principal axis), where $\epsilon_{\theta\theta}$ vanishes without loss.

As with spiral laminates, this enhancement applies to one winding only; $-m$ takes the rapidly decaying root. Radial orientation (axes along $\hat r$ and $\hat\theta$) serves both windings with $G=G_{\rm mat}(|\epsilon_r|/|\epsilon_\theta|)^{1/2}=G_{\rm mat}\sqrt L$ when the larger modulus is radial, within a factor $1+1/L$ of Eq.~(\ref{eq:crystal}). Axis curvature is essential: a single flake of fixed laboratory orientation has solutions in powers of $x/\sqrt{\epsilon_x}\pm iy/\sqrt{\epsilon_y}$, giving integer exponents and $G=1$ regardless of anisotropy (it canalizes without magnifying).

\emph{Crystals with the optic axis in the plane.} For h$^{11}$BN with an in-plane optic axis, the principal values are $\epsilon_t$ and $\epsilon_z$ (Sec.~S10). At 1500~cm$^{-1}$, $L=1.51$ and $G_{\rm cr}=237$, while radial orientation (basal planes radial) reaches 142. Across the upper reststrahlen band, $G_{\rm cr}$ peaks at 261 (1450~cm$^{-1}$) and the radial orientation peaks at 215 (1422~cm$^{-1}$, $\epsilon_t=-17.4+0.39i$, $L=5.9$, where $G_{\rm cr}=251$), nearly twice the concentric ZnSe laminate. These are bulk predictions for spatially varying crystal axes, and the spiral orientation approaches $G_{\rm cr}$ at small loss [$G/G_{\rm cr}=\cos^2(\delta/4)$ at $L=1$]. Natural hBN gives $G_{\rm cr}=73$ at 1500~cm$^{-1}$.

For $\alpha$-MoO$_3$ in the plane of its layers~\cite{AlvarezPerez2020}, the best values occur at 778~cm$^{-1}$ (12.9~$\mu$m, where $\epsilon_{[001]}<0<\epsilon_{[100]}$): $G_{\rm mat}=13$, $L=10.7$, and $G_{\rm cr}=48$ (radial: 44). Its other in-plane band gives 34. Broad phonon linewidths keep $\alpha$-MoO$_3$ well below h$^{11}$BN, showing that loss rather than anisotropy is the bottleneck (\texttt{c31\_crystals\_inplane.py}).

\paragraph*{Numerical simulations testing Theorem 7 (\texttt{c30\_anisotropic.py}).} We confirmed the pointwise lemma of Eq.~(\ref{eq:crystallemma}) on $3\times10^5$ random tensors spanning the entire sector, finding the smallest eigenvalue of the difference non-negative to within $3\times10^{-6}$. Across $2\times10^5$ homogeneous spiral crystals with random moduli, phases, loss angles, and tilt angles, the largest ratio to Eq.~(\ref{eq:crystal}) is 1.0000.

We also tested exact transfer matrices for $2\times10^4$ random crystal--dielectric stacks with independent layer orientations. Their Bloch decay never falls below $s_0|m|\int\sqrt{s/t}\,du$, with a minimum ratio of 1.003. Finally, we solved quadratic eigenproblems on 480 elements for 64 dilation-invariant geometries, covering random grains, single flakes, and crystal--dielectric sectors. Every case satisfies $\sum_{j\le12}\gamma_j\ge s_0\sum_j\sqrt{\nu_j}$ (minimum ratio 1.37), with single flakes giving integer exponents. Low-symmetry monoclinic and triclinic crystals, whose reactive and dissipative tensors have distinct principal axes and support hyperbolic shear polaritons~\cite{Passler2022}, lack a real rotation $R$, leaving their sharp constant open.

\section{S4. Single-guided-wave limit}
\paragraph*{Theorem 8.} Let the field be carried by one guided wave, such as a gap plasmon or a thin-film polariton, compressed by geometry. In the plane its effective equation is $\nabla\cdot(p\nabla\psi)+pk^2\psi=0$ with real impedance $p(\rho)>0$ and local wavenumber $k=\kappa(\rho)e^{i\phi}/\rho$, where the profile $\kappa(\rho)$ is arbitrary. Then channel $m$ decays by at least $M^{-2|m|\sin2\phi}$, i.e., $G_{\rm wave}=1/\sin2\phi=(Q+Q^{-1})/2$.

\noindent\emph{Proof.} In $u=\ln\rho$ the channel obeys $(p\psi')'+p(\kappa^2e^{2i\phi}-m^2)\psi=0$. With $\tau=2\phi$, normalize the twisted flux as $\F=\mathrm{Im}(e^{-2i\phi}\psi^*p\psi')/\sin2\phi$. Then
\begin{equation}
\F'=\frac{\mathrm{Im}\!\left[e^{-2i\phi}\left(p|\psi'|^2-p(\kappa^2e^{2i\phi}-m^2)|\psi|^2\right)\right]}{\sin2\phi}=-p\left(|\psi'|^2+m^2|\psi|^2\right).
\end{equation}
The wavenumber profile $\kappa$ cancels exactly, which is why no grading of the wave can help. The rest follows Theorem 1. $\square$ Figure~\ref{fig:s1}(a) confirms the limit on randomly graded media. A two-material composite and a hyperbolic wire medium break its hypotheses and enter the forbidden region (dashed and dash-dotted).

\paragraph*{Physical reading.} For small loss, $\F\simeq J/2\phi-\tfrac12p(|\psi|^2)'$, where $J=\mathrm{Im}(\psi^*p\psi')$ is the transported power. Averaged over oscillations, the power lost per $e$-fold is therefore $2\phi\simeq2/Q$ times the stored gradient energy $p(|\psi'|^2+m^2|\psi|^2)$. With $\psi=|\psi|e^{i\chi}$ this energy is at least $p|\psi|^2(\chi'^2+m^2)\ge2|m|J$. Hence, to carry power with angular momentum $m$ outward, a wave must store energy at least $2|m|$ times that power per $e$-fold. Loss then removes at least $4|m|/Q$ of the power per $e$-fold. To first order in $\phi$, the same steps reduce to $m^2A^2+J^2/A^2\ge2|m|J$ for the amplitude $A$ of a lossless Bloch wave.

\paragraph*{Extensions of Theorem 8.} If the loss angle $\phi$ varies with radius while remaining above $\phi_0$, setting $\tau=2\phi_0$ makes the potential term contribute an extra non-positive amount, so the bound holds with $\phi_0$. Because any $\phi_0\le\min\phi$ works, the decay rate is at least $|m|\sin[2\min(\phi_{\min},\pi/4)]$. For a TM field in a medium $\epsilon(\rho)$, we have $p=1/\epsilon$ and $s=k_0^2r^2$; multiplying the channel equation by $e^{2i\phi}$ with $2\phi=\arg\epsilon$ directly recovers Theorem~8.

In three dimensions, setting $u=\ln r$ and $P=rp$ yields $(P\psi')'+P[\kappa^2e^{2i\phi}-\ell(\ell+1)]\psi=0$ for each spherical harmonic $Y_{\ell m}$, replacing $m^2$ by $\ell(\ell+1)$. When $p$ is constant, the substitution $\psi=r^{-1/2}\chi$ sharpens this to $(\ell+\tfrac12)^2$. In a spherically symmetric medium, both TE and TM Debye potentials obey this form, extending the bound to every multipole of the full vector field. For periodic profiles $\kappa(u)$ and $p(u)$, an independent proof uses the Bloch mode $\psi=e^{-\gamma u}\chi$. Period averaging yields a flux balance $2\gamma J=X\sin2\phi$ and a virial identity $D=(\gamma^2-m^2)A+X\cos2\phi$, where $A,J,D,X$ are the weighted averages of $|\chi|^2$, $\mathrm{Im}\chi^*\chi'$, $|\chi'|^2$, and $\kappa^2|\chi|^2$; combining them with $J^2\le AD$ again gives $m^2\le\gamma^2/\sin^22\phi$.

\section{S5. From twisted flux to transmitted power}
Place the graded section between two uniform guides (leads). In a lead, the field is $\psi=a\,e^{i\beta u}+b\,e^{-i\beta u}$ with $\mathrm{Im}\,\beta>0$, and the twisted flux evaluates to
\begin{equation}
\F=\frac{p}{\sin2\phi}\Big[\mathrm{Re}(e^{-2i\phi}\beta)\left(|a|^2-|b|^2\right)-2\,\mathrm{Im}(e^{-2i\phi}\beta)\,\mathrm{Im}(b^*a)\Big].
\end{equation}
Every passive mode satisfies $\mathrm{Re}(e^{-2i\phi}\beta)>0$. In the output lead, only the outgoing wave exists, so $\F_{\rm out}=C_{\rm out}|ta|^2$ with transmission amplitude $t$ and $C_{\rm out}=p\,\mathrm{Re}(e^{-2i\phi}\beta_{\rm out})/\sin2\phi$. In the input lead, maximizing over the reflected amplitude $b$ gives $\F_{\rm in}\le C_{\rm in}|a|^2$ with $C_{\rm in}=p|\beta_{\rm in}|^2/[\mathrm{Re}(e^{-2i\phi}\beta_{\rm in})\sin2\phi]$.

Combining these end relations bounds the power transmission $T_m$ of channel $m$ by
\begin{equation}
T_m\ \le\ C\,M^{-2|m|/G},
\end{equation}
where $C$ collects $C_{\rm in}/C_{\rm out}$ and the ratio of lead admittances that convert $\F$ into active power. For identical propagating guides above cutoff, $C=|\beta|^2/[\mathrm{Re}(e^{-2i\phi}\beta)]^2$ lies between 1 and 1.9 across $1^\circ\le\phi\le40^\circ$, and equals 1 for the optimal guide. Because $C$ depends solely on the input and output leads rather than on $M$ or the interior structure, internal resonances cannot enlarge it. It scales as $1/\sin^22\phi$ only when the input lead itself is evanescent.

\paragraph*{Compression.} The same inequality governs waves traveling inward ($\F<0$), whose $|\F|$ decays inward at the identical rate. The limit therefore also bounds the nanofocusing of light carrying angular momentum $m\ne0$. Across 300 random profiles, inward transmission never exceeds half the bound.

\paragraph*{Near-field (evanescent) ends.} When both input and output are evanescent, the end constant need not be of order unity because surface resonances can amplify near fields, as in Pendry's lens~\cite{Pendry2000}. Quasi-statically, a silver slab of thickness $d$ ($\epsilon_m=-18.3+0.48i$) between matched dielectrics ($\epsilon_d=18.3$) transmits an evanescent wave with $|t|=2.7$, 19, 31, and 5.3 at $k_xd=1$, 3, 5, and 7. Relative to the bare near field, the field is amplified 7, 380, $4.6\times10^3$, and $5.8\times10^3$ times.

Relative to the bound, however, the end factor $C=|t|^2e^{2k_xd/G_{\rm mat}}$ remains below $1.1\times10^3$, well under $G_{\rm mat}^2=5.8\times10^3$. The exponential decay \emph{rate} is untouched. Resonances enter solely through $C$, raising $\ln(CS)$ by at most about $2\ln G$ in these examples.

\section{S6. Ray picture: why the optimum is a \texorpdfstring{$45^\circ$}{45 deg} spiral}
\begin{figure}[ht]
\includegraphics[width=0.62\columnwidth]{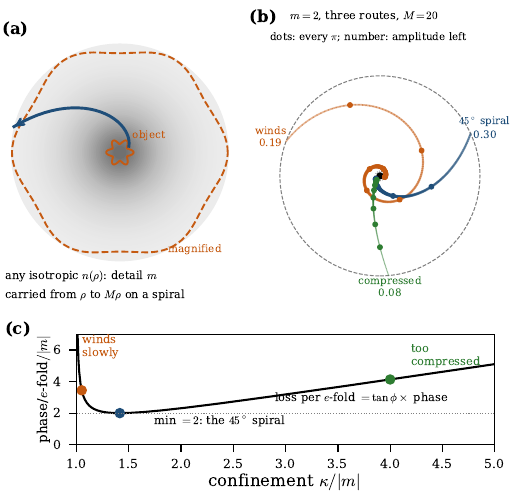}
\caption{The spiral picture. (a) Angular detail $m$ is carried outward through an isotropic medium with any radial profile $n(\rho)$. (b) One channel ($m=2$) travels on a logarithmic spiral whose pitch is set by the confinement $\kappa$: tightly wound ($\kappa=1.05|m|$), $45^\circ$ ($\kappa=\sqrt2|m|$) or nearly radial ($\kappa=4|m|$); dots mark every $\pi$ of phase, numbers the amplitude left after $M=20$ ($\tan\phi=0.1$). (c) Phase, hence stored energy per unit power, per $e$-fold, $\kappa^2/\beta_m$: smallest, $2|m|$, on the $45^\circ$ spiral.}
\label{fig:spiral}
\end{figure}

Figure~\ref{fig:spiral} expands Fig.~2(b,c) of the main text. Panel~(a) illustrates the setup, in which angular detail $m$ travels outward through an isotropic medium with a radial index profile. In any centrally symmetric medium, a ray conserves Bouguer's invariant $L=k_0n\rho\sin\vartheta$, where $n$ is the refractive index, $\rho$ the radius, and $\vartheta$ the angle between the ray and the radial direction. For channel $m$, $L$ equals $|m|$. Using $ds=d\rho/\cos\vartheta$ and $k_0n=L/(\rho\sin\vartheta)$, the optical phase accumulated from $\rho$ to $M\rho$ is
\begin{equation}
\int k_0n\,ds=\int_\rho^{M\rho}\frac{2L}{\sin2\vartheta}\,\frac{d\rho}{\rho}\ \ge\ 2|L|\ln M .
\end{equation}
Equality holds only when $\vartheta=45^\circ$ everywhere. That trajectory is a logarithmic spiral [Fig.~\ref{fig:spiral}(b)], requiring a scale-invariant index profile $n=\sqrt2|L|/(k_0\rho)$. In this medium, each channel is a plane wave $e^{i\beta u+im\varphi}$ on the cylinder $(u,\varphi)$ with $\beta^2+m^2=\kappa^2$. Its phase per $e$-fold is $\kappa^2/\beta$, reaching its minimum of $2|m|$ at $\kappa=\sqrt2|m|$ [Fig.~\ref{fig:spiral}(c)]. Since each radian of phase attenuates amplitude by $\tan\phi$, the ray picture reproduces the small-loss form $2|m|\tan\phi$ of the exact rate $|m|\sin2\phi$.

\section{S7. Exact scale-invariant lenses}
\paragraph*{Mellin modes.} For $\nabla\cdot(p\nabla\psi)+pk^2\psi=0$ with $k=\kt/\rho$ and $p\propto\rho^a$, switching to $u=\ln\rho$ gives a constant-coefficient equation. Its modes
\begin{equation}
\psi_m=e^{(i\beta_m-a/2)u+im\varphi},\qquad\beta_m^2=\kt^{\,2}-m^2-a^2/4 ,
\end{equation}
are exact at every radius without reflections, so no adiabatic approximation is needed. Setting $\kt=|m|\sqrt{2\cos2\phi}\,e^{i\phi}$ gives $\beta_m=|m|e^{2i\phi}$, saturating the single-wave limit.

\paragraph*{The adiabatic lens is a Mercator map.} On a sphere of radius $R$, the adiabatic lens of Cang \textit{et al.}~\cite{Cang2015} obeys $U''+\cot\theta\,U'+[k_s^2R^2-m^2/\sin^2\theta]U=0$ for the channel field $U(\theta)$, where $k_s$ is the local surface-wave wavenumber. Taking $k_s=k_p/\sin\theta$ with constant $k_p$ and introducing the Mercator coordinate $u=\ln\tan(\theta/2)$ transforms this into $U_{uu}+(k_p^2R^2-m^2)U=0$.

This is an exact Mellin channel with $\kt=k_pR$, valid even for complex $k_p$, and direct numerical integration matches it to $2\times10^{-9}$. In that work, Eq.~(4) for the ray trajectory should read $\varphi(\theta)=\varphi(\pi/2)+[\varphi_0-\varphi(\pi/2)]\ln\tan(\theta/2)/\ln\tan(\theta_0/2)$, where $\varphi_0$ is the launch azimuth at polar angle $\theta_0$. Reaching the equator on a sphere requires a propagation length of $\ln(2M)$ instead of $\ln M$, introducing a slight curvature penalty.

\paragraph*{A metal cone touching a metal plane.} Place the point of contact at the origin. Metal of permittivity $\epsilon_m$ fills the half-space $\theta>\pi/2$ and the cone $\theta<\theta_c=\pi/2-\alpha$, while a dielectric $\epsilon_d$ occupies the conical gap $\theta_c<\theta<\pi/2$. Laplace's equation separates as $\Phi=r^{\nu}\Theta(\theta)e^{im\varphi}$ with $\nu=-\tfrac12+i\beta$ in terms of complex-degree associated Legendre functions: $\Theta=P_\nu^{-m}(\cos\theta)$ inside the cone, $\Theta=P_\nu^{-m}(-\cos\theta)$ in the half-space, and a linear combination of the two inside the gap.

Enforcing continuity of $\Phi$ and $\epsilon\,\partial_\theta\Phi$ at both interfaces produces a $4\times4$ determinant whose zeros give the exact modes. We evaluate this determinant in 40-digit arithmetic and track each root continuously from lossless to lossy permittivity. At small gap angles, the modes approach the thin-gap value $\kt=2\,\mathrm{artanh}(-\epsilon_d/\epsilon_m)/\tan\alpha$ (Table~\ref{tab:cone}).

\begin{table}[ht]
\singlespacing
\caption{\label{tab:cone}Exact cone-on-plane exponents $\beta_m$ compared with the thin-gap value $\sqrt{\kt^2-m^2}$ with $\kt=2\,\mathrm{artanh}(-\epsilon_d/\epsilon_m)/\tan\alpha$ ($\epsilon_d=1$; Au: $\epsilon_m=-11.73+1.23i$; Ag: $\epsilon_m=-18.3+0.48i$). The last column is the single-wave limit $|m|\sin2\phi$; every exact mode lies above it.}
\footnotesize
\begin{ruledtabular}
\begin{tabular}{lccccc}
metal, $\alpha$ & $m$ & $\beta_m$ (exact) & $\beta_m$ (thin gap) & deviation & $|m|\sin2\phi$\\ \hline
Au, $2^\circ$ & 0 & $4.878+0.507i$ & $4.841+0.510i$ & 0.8\% & 0\\
Au, $2^\circ$ & 1 & $4.773+0.519i$ & $4.737+0.521i$ & 0.7\% & 0.207\\
Au, $2^\circ$ & 2 & $4.444+0.560i$ & $4.414+0.559i$ & 0.7\% & 0.415\\
Au, $2^\circ$ & 4 & $2.815+0.893i$ & $2.818+0.876i$ & 0.6\% & 0.830\\
Au, $5^\circ$ & 1 & $1.710+0.247i$ & $1.658+0.237i$ & 3.2\% & 0.207\\
Ag, $2^\circ$ & 1 & $3.010+0.087i$ & $2.967+0.087i$ & 1.5\% & 0.052\\
Ag, $2^\circ$ & 2 & $2.424+0.109i$ & $2.409+0.107i$ & 0.6\% & 0.105\\
Au, $20^\circ$ & 0 & $0.684+0.065i$ & $0.464+0.049i$ & 47\% & 0\\
\end{tabular}
\end{ruledtabular}
\end{table}

\section{S8. Beyond Theorem 2: wire media, optical gain, and diffusive waves}
\paragraph*{Azimuthal structure (wire media).} For constant $\epsilon_r$ and $\epsilon_\theta$, Laplace's equation $\nabla\cdot(\hat\epsilon\nabla\Phi)=0$ gives channels $r^{\pm|m|\sqrt{\epsilon_\theta/\epsilon_r}}$. In radial wire media, where $\epsilon_r$ is the parallel average and $\epsilon_\theta$ is the series average, the optimum decay is $0.0081|m|$ for Ag and $0.040|m|$ for Au at 633~nm. These rates are 0.61 and 0.75 of the axisymmetric limit. Because radial wires break axial symmetry, Theorem~2 does not apply, and they also require a wire spacing finer than the target resolution. They remain bounded by Theorem~3 (Sec.~S3B), whose air-contrast factor is $K_c=2.26$ for Ag and $1.86$ for Au.

\paragraph*{Topology optimization from random pixels (bottom-up test of Theorem 3).} To test Theorem~3 without assuming any geometry, we optimized $16\times16$ pixelated unit cells in $(u,\theta)$ starting from random noise at $m\Lambda=0.5$ (\texttt{c20\_topopt\_big.py}). Maximizing the exact Bloch figure of merit $G$ of one channel (Sec.~S3B, \texttt{c17}), we used gradient ascent with a periodic density filter and continuation to binary pixels. The interpolation $\epsilon=\epsilon_d^{1-\rho}\epsilon_m^\rho$ keeps grey pixels inside the material sector and contrast bounds.

For Ag and air, all seven runs converged to oblique stripes that map to logarithmic spirals in the lens plane [Fig.~\ref{fig:smmicro}(b,c)]. They reached $G=1.88$--$1.92\,G_{\rm mat}$ for one winding and about $0.22\,G_{\rm mat}$ for the opposite winding. The best run gives the $45^\circ$ stripe pattern ($1.915\,G_{\rm mat}$), while the optimal tilt of $63.7^\circ$ corresponds to $(1,2)$ stripes reaching $2.03\,G_{\rm mat}$ and approaching $G^*=2.26\,G_{\rm mat}$ on finer grids.

For h$^{11}$BN and air, the best run reached $1.03\,G_{\rm mat}$ against $G^*=1.29\,G_{\rm mat}$. No run broke the bound, with a smallest decay-to-bound ratio of 1.19. Optimizing both windings together poses a non-smooth max--min problem, for which gradient ascent found $0.5$--$0.8\,G_{\rm mat}$, below radial fins ($1.81\,G_{\rm mat}$ for Ag/air).

\paragraph*{Two lossy materials with losses in different terms.} The sector hypothesis requires a single loss phase. A passive two-layer cell with $Q=10$ in each layer shows what happens when one layer puts loss in $p$ and the other in $s$. At $\tan\phi=0.1$ and $m=3$, layer~1 has $\kappa=17.35$, $p=0.73e^{-2i\phi}$, and width 0.020, while layer~2 has $\kappa=3.00$, $p=0.26$, and width 0.141. The cell decays at $0.158$ per $e$-fold, below the single-wave limit of $0.594$, because each loss sits where its field is weak. Its effective medium $k_{\rm eff}^2=\langle pk^2\rangle\langle p^{-1}\rangle$ has $Q_{\rm eff}=86$, and the cell obeys the bound evaluated with $Q_{\rm eff}$.

\paragraph*{Optical gain.} The proofs of Theorems~2--7 require only that all permittivities fall inside a closed sector $\{\alpha\le\arg\epsilon\le\alpha+\pi-\Delta\}$ with $\Delta>0$. Choosing $\tau=\alpha+\pi-\Delta/2$ gives ${\rm Im}(e^{-i\tau}\epsilon)\le-\sin(\Delta/2)|\epsilon|$ everywhere, so every bound holds with $\delta$ replaced by the sector gap $\Delta$. One lossy medium paired with lossless dielectrics simply has $\Delta=\delta$.

Optical gain enters directly through this sector gap. A gain metal ($\epsilon=|\epsilon|e^{-i(\pi-\delta_g)}$) paired with lossless dielectrics spans $[-(\pi-\delta_g),0]$, giving $\Delta=\delta_g$ and the exact same limit as a lossy metal of equal $|\epsilon'|/|\epsilon''|$ (equivalently, $\Phi^*$ solves the passive conjugate problem with identical $|\Phi|$). Pairing a lossy metal (phase $\pi-\delta$) with an amplifying host (phase $-\delta_h$) narrows the gap to the net loss angle $\Delta=\delta-\delta_h$.

Once the constituents span a half-plane or more ($\delta_h\ge\delta$, or lossy and amplifying metals combined), no sector exists and the twisted flux need not decay. Stability (the lasing threshold) and amplifier noise then take over. Complex-frequency excitation rotates all permittivities uniformly and behaves in the same way~\cite{Guan2023,Kim2023}.

\noindent\emph{Amplifier noise.} A channel whose loss is balanced by distributed gain (inversion factor $n_{\rm sp}\ge1$) acts as a chain of phase-insensitive linear amplifiers~\cite{Caves1982}. Under unit net gain, $d\bar n/du=(g-g_l)\bar n+gn_{\rm sp}$ with $g=g_l$, it adds $n_{\rm add}\simeq n_{\rm sp}A_m$ photons of amplified spontaneous emission per mode, where $A_m=2|m|\ln M/G$ is the loss-only decay exponent. With $S$ input photons per channel, coherent detection gives an output signal-to-noise ratio of $S/(1+n_{\rm add})$. Requiring it to exceed unity yields $2|m|_{\max}\ln M/G\le(S-1)/n_{\rm sp}$, or for $N\simeq2|m|_{\max}$ resolved points (Sec.~S9),
\begin{equation}
N\ln M\ \lesssim\ G\,S/n_{\rm sp}\qquad\text{(ideal gain)},
\label{eq:gain}
\end{equation}
in place of $N\ln M\lesssim G\ln S$ without gain. At $S=10^4$ and $n_{\rm sp}=1$, ideal gain permits roughly $10^3$ times more channels before saturation, stability, and fabrication intervene. Gain thus trades the exponential cost of absorption for a linear noise cost: stored reactive energy is paid in spontaneous emission rather than signal decay. Relevant experimental steps include loss-compensated metamaterials~\cite{Xiao2010}, parity--time lasers~\cite{Feng2014}, and low-loss sodium plasmonics that raise $G$ directly~\cite{WangNa2020}.

\paragraph*{Diffusive waves (Theorem 9).} Heat conduction and diffuse light obey $\nabla\cdot(D\nabla\psi)+s\psi=0$ with real $D>0$ in every medium. The potential term is $s=i\omega c_v$ for heat ($c_v$: heat capacity) and $s=i\omega/v-\mu_a$ for diffuse light ($v$: light speed in the medium; $\mu_a$: absorption coefficient), so $\pi/2\le\arg s\le\pi$. With $\tau=\pi/2$, Eq.~(\ref{eq:sector}) holds with $s_0=1$. Any composite symmetric about an axis therefore decays at least as fast as the bare near field: diffusive waves cannot be magnified.

\section{S9. Shannon form of Abbe's theory: information capacity and the generalized Abbe equation}
\paragraph*{Shannon form of the theorem.} A coherently read channel carries $\log_2(1+ST_m)$ bits~\cite{Shannon1949}, so the usability threshold $T_m\ge1/S$ requires at least one bit. In free space, Abbe's cutoff produces a sharp step: $N_A=2n\ell/\lambda_0$ channels pass at $T\simeq1$ across a field of view $\ell$, and none pass beyond.

Total information then factorizes into Abbe's channel count times Shannon's bits per channel, $I\simeq N_A\log_2(1+S)$~\cite{ToraldoDiFrancia1955,FellgettLinfoot1955,Gabor1961,Lukosz1966,CoxSheppard1986,Goodman2005}. Beyond the cutoff, transmission decays exponentially and the two factors merge. Channel count then grows as $\ln S$ [Eq.~(\ref{eq:budgetS})], while total information scales as $\ln^2S$ [Eq.~(\ref{eq:capS}); see also Refs.~\cite{Narimanov2019,Amaolo2024}].

\paragraph*{Information per shot.} Treating the channels as independent Gaussian links read out coherently at input signal-to-noise ratio $S$, with $g=1/G$ and $T_m=M^{-2g|m|}$, gives
\begin{equation}
I=\sum_m\log_2\!\left(1+S\,M^{-2g|m|}\right)\simeq\frac{1}{g\ln M\,\ln2}\int_0^\infty\ln\!\left(1+Se^{-y}\right)dy=\frac{-\mathrm{Li}_2(-S)}{g\ln M\,\ln2}\simeq\frac{\tfrac12\ln^2S+\pi^2/6}{g\,\ln2\,\ln M}.
\label{eq:capS}
\end{equation}
By Theorem~5, the same expression bounds any 2D imager regardless of geometry after setting $g=1/G_c$, replacing $S$ by $CS$, and omitting $m=0$. Exact sums agree to 0.3\% at $g=0.02$ and $0.2$, and to 9\% at $g=1$ where channel discreteness matters ($M=25$, $S=10^4$). A single-$\kappa$ scale-invariant lens achieves about 70\% of this ceiling. For small $\phi$, $\mathrm{Im}\,\beta_m\simeq\phi\kappa^2/\sqrt{\kappa^2-m^2}$, yielding $I_{\rm lens}=4h(q)\,I$ with $h(q)=q\sqrt{1-q^2}-q^2\arccos q$ and $q=2\phi\kappa\ln M/\ln S$, whose maximum is $I_{\rm lens}/I\to0.72$ at $q^*\simeq0.39$.

Like Shannon's theorem, this bound pairs a converse with an achievability result. Theorem~5 bounds every passive 2D geometry by an axisymmetric lens with $G_c$, while matched concentric laminates attain $G_{\rm mat}$ (Sec.~S3A) and $G_c\to G_{\rm mat}$ for matched media. From $\ln({\rm NA}_{\rm eff}/n)=(G/N)\ln S$ below, doubling $G$ is worth squaring $S$, and by Sec.~S10, halving the phonon linewidth of a polar crystal has the same effect.

At $M=100$ and $S=10^4$, exact sums yield 15 bits per shot in free space, 830 bits at $G=60$, and 1600 bits at $G=116$. The h$^{11}$BN laminate of Sec.~S11 delivers 850 bits, about half the 1600-bit ideal at $G_{\rm mat}=116$, for two reasons.

First, its outer radius keeps only 93 propagating channels, for which an ideal $G=116$ spectrum carries 990 bits. Second, its 5-nm layers lower the effective $G$ to about 60 in a quasi-static fit and about 70 in full-wave channels ($T_{46}=19.7/S$), yielding 850 bits. All of this information comes from a $0.4~\mu$m-diameter object that Abbe's limit in ZnSe ($\lambda_0/2n=1.38~\mu$m) reduces to one channel ($|m|\le k_0nr_{\rm in}=0.45$).

\paragraph*{Generalized Abbe equation (main-text Eqs.~(4) and (5)).} Channel $m$ remains above noise while $T_m\ge1/S$. With $T_m\le CM^{-2|m|/G}$, usable channels satisfy $2|m|\ln M\le G\ln(CS)$. The $2m_{\max}+1$ usable channels resolve $N=2m_{\max}$ points and obey
\begin{equation}N\ln M\le G\ln(CS),\label{eq:budgetS}\end{equation}
or $N\ln M\le G\ln S$ for $C=1$. This holds rigorously in the quasi-static zone of an axisymmetric lens with propagating ends, whereas near-field ends can raise $C$ up to roughly $G_{\rm mat}^2$ (Sec.~S5). Resolving $\Delta x=\pi r_{\rm in}/m_{\max}$ at the input requires all channels to propagate at the output ($k_0nr_{\rm out}\ge m_{\max}$), meaning $M\ge\lambda_0/(2n\Delta x)$. Eliminating $M$ gives
\begin{equation}
\Delta x\ \gtrsim\ \frac{\lambda_0}{2\,{\rm NA}_{\rm eff}},\qquad {\rm NA}_{\rm eff}=n\,S^{G/N}.
\label{eq:abbeS}
\end{equation}
This mirrors Abbe's $\Delta x=\lambda_0/(2n\sin\alpha)$ with $\sin\alpha\le1$ replaced by $S^{G/N}$, or equivalently $N\ln({\rm NA}_{\rm eff}/n)\lesssim G\ln S$.

Because both $N$ and $\Delta x$ depend on resolution, we fix the field of view $\ell$ with Abbe count $N_A=2n\ell/\lambda_0$. Setting $N=RN_A$ with super-resolution factor $R={\rm NA}_{\rm eff}/n$ yields $R\ln R\lesssim(G/N_A)\ln S$, where only $R$ varies with resolution. For the h$^{11}$BN laminate ($\ell=1.26~\mu$m in ZnSe, $N_A=0.91$, $R=101$, $N=92$ points from 93 channels), $R\ln R=468$, well below $(G_{\rm mat}/N_A)\ln S=1180$. The lens is therefore output-limited rather than loss-limited.

Equation~(\ref{eq:abbeS}) assumes axial symmetry, $C=1$, the quasi-static limit, and output propagation. For an $N_s$-fold microstructured lens ($N_s\ge2m_{\max}$), the same steps hold per Bloch class with $G\le G^*$ (Theorem~3) and $|m|$ replaced by $\mu_m$. Without symmetry, Theorem~5 bounds the capacity [Eq.~(\ref{eq:capbound})] using $G_c=G_{\rm mat}K_{\rm PS}(c)$, and the channel count holds up to a factor of two, $k\ln M\le2G_c\ln(CS)$.

\paragraph*{Closed solution for a fixed field of view (main-text Eq.~(6)).} Writing $x=G\ln S/N_A$, the budget $R\ln R\lesssim x$ solves explicitly to $R=x/W(x)$ via the Lambert function $W$, giving $\Delta x_{\min}=(\lambda_0/2n)\,W(x)/x=\ell\,W(x)/(G\ln S)$. For wide fields ($x\ll1$), $R\simeq1+x$, recovering Abbe's limit. For narrow fields ($x\gg1$), $W(x)\simeq\ln x-\ln\ln x$, so $\Delta x_{\min}\simeq\ell\ln x/(G\ln S)$ scales linearly with field size. Physically, a near-field detail fades over its own scale while magnification must carry it across a distance set by $\ell$, replacing $\lambda_0$ by $\ell$.

For the h$^{11}$BN lens ($N_A=0.91$, $S=10^4$, $G=116$), we have $x=1180$ and $R=218$. Bulk loss allows 6.3~nm, and the effective $G\approx60$--70 of the 5-nm rings allows 10--11~nm, both below the 13.7~nm set by the outer radius. Main-text Fig.~1(a) plots $T=\exp[-(N_A/G)\,x\ln x]$ at $N_A=100$, where each channel is magnified until it radiates. Its one-bit crossings at $x=R=3.0$ (hBN, $G=36$) and $6.0$ (h$^{11}$BN, $G=116$) match main-text Fig.~1(c) at $N_A=100$.

\paragraph*{Generalized Abbe theorem (Maxwell's equations, layered lenses).} Theorem~2$''$ removes both the quasi-static and output assumptions. Any channel reaching the far field must cross the turning radius $r_c(m)=m/(k_0n_{\max})$, up to which its twisted flux decays by at least $\exp[-(2m/G)J(U)]$ with $U=\ln(r_c/r_{\rm in})$. Combining $T_m\ge1/S$, $T_m\le C\,e^{-(2m/G)J}$, and $J(U)\ge U-(1-\ln2)$ gives $U\le G\ln(CS)/N+1-\ln2$ for $N\simeq2m_{\max}$. Substituting $\Delta x=\pi r_{\rm in}/m_{\max}=(\lambda_0/2n_{\max})e^{-U}$ yields
\begin{equation}
\Delta x\ \ge\ \frac{2}{e}\,\frac{\lambda_0}{2\,n_{\max}\,(CS)^{G/N}} .
\label{eq:abbeMax}
\end{equation}
For $N\gg G\ln(CS)$, this reduces to Abbe's limit with $n_{\max}$ in place of $n\sin\alpha$, up to the turning-point factor $2/e$.

The tapered h$^{11}$BN films of Sec.~S11 lie within a factor of 7 of Eq.~(\ref{eq:abbeMax}), mainly because a single-$\kappa$ taper is optimal for only one channel. The h$^{11}$BN laminate sits further above its loss-limited curve. Even at its finite-period effective $G\approx60$ (fitted over $m=20$--40, rising to $\approx80$ at half the period), the budget permits $M$ up to $S^{60/92}\approx400$ for $N=92$. Its resolution is thus fixed by the outer-radius cutoff $\Delta x\simeq\lambda_0/(2nM)$ ($n=2.41$, $M\approx100$).

\paragraph*{Lithography (read inward).} Twisted-flux inequalities bound $|\F|$ along the propagation direction. An inward wave launched from $r_{\rm out}$ therefore has opposite-sign $\F$ whose magnitude decays inward at the same rate, giving $T_m^{\rm in}\le C\,M^{-2|m|/G}$ (verified across 300 random profiles, Sec.~S12).

In the dose formulation, a mask at $r_{\rm out}$ (in index $n$, where $|m|\le k_0nr_{\rm out}$ propagate) projects onto a resist at $r_{\rm in}$. Printing a target spectrum $b_m$ requires launching $a_m=b_m/t_m$, so illumination exceeds resist power by $\sum|b_m|^2T_m^{-1}/\sum|b_m|^2\ge M^{2|m|_{\max}/G}/C$. Capping this ratio at $S$ (set by heating, damage, and stray light) gives $2|m|_{\max}\ln M\le G\ln(CS)$ and $\Delta x_{\rm print}\gtrsim\lambda_0/[2n\,S^{G/N}]$. In the stochastic formulation without pre-compensation, channel $m$ prints modulation $\sim 2|t_m||a_m/a_0|$ against photon shot noise $n_{\rm ph}^{-1/2}$ for $n_{\rm ph}$ absorbed photons per feature. Recording the feature requires $T_m\gtrsim1/(4n_{\rm ph})$, recovering the identical law with $S\simeq4n_{\rm ph}$.

As a concrete example, bulk silver at the 365-nm i-line ($G_{\rm mat}\approx21$) with $M=4$ and $n=1.5$ gives $\Delta x=\lambda_0/(2nM)\approx30$~nm. At $S=10^4$, $2|m|_{\max}\ln4\le21\ln10^4$ permits $|m|_{\max}\approx70$, or roughly 140 channels across a $0.7~\mu$m-radius ring. Thin-film damping reduces $G$ (Sec.~S10), leaving about 20 channels in the full-wave 10-nm silver laminate of Sec.~S3A. Related lithography schemes include planar superlenses~\cite{Fang2005} and demagnifying multilayers~\cite{Xiong2008}.

\paragraph*{Free space ($G=1$): three classical limits.} Setting $G=1$ reproduces three classical optical bounds (\texttt{c32\_free\_space.py}).

In wide fields ($N\gg\ln S$), $S^{1/N}\to1$ and Eq.~(\ref{eq:abbeS}) reduces to Abbe's limit; at $G=1$ and $S=10^4$, $S^{1/N}$ is 2.5 at $N=10$ and 1.1 at $N=100$. In fixed-field form, $R-1\lesssim\ln S/N_A$ for $N_A\gg\ln S$ (just 0.1\% at $N_A=S=10^4$), matching the $O(\ln S)$ extra degrees of freedom of band-limited extrapolation~\cite{LandauWidom1980,Kosarev1990}. A finite aperture replaces $n$ by $n\sin\alpha$. Abbe's limit is thus the limit of wide fields at finite $S$, rather than $S\to\infty$ where analytic continuation resolves without bound~\cite{Harris1964}.

In the planar near-field limit ($r_{\rm in}\to\infty$, standoff $d=r_{\rm in}\ln M$, $k=m/r_{\rm in}$), the budget $2|m|\ln M\le G\ln S$ becomes $2kd\le G\ln S$. Detail $\Delta x=\pi/k$ therefore survives at most a standoff
\begin{equation}
d\ \le\ \frac{G\,\Delta x\,\ln S}{2\pi} .
\label{eq:reach}
\end{equation}
At $G=1$, this is exact for a vacuum gap (retardation alters $d$ by under $0.3\%$ for $d\le\lambda_0/20$) and recovers Synge's probe rule $\Delta x\simeq0.68\,d$ at $S=10^4$~\cite{Synge1928,AshNicholls1972}. By Sec.~S3A, passive matter extends this near-field reach by at most a factor $G$.

Finally, a small source of radius $a$ radiates channel $m$ only past its turning radius $r=|m|/k_0$ [or $|m|/(nk_0)$ in index $n$, giving $T_0\simeq(nk_0a/|m|)^{2|m|}$]. Integrating Theorem~2$''$ at $\epsilon=1$ ($G=1$) from $a$ to $|m|/k_0$ bounds the radiated fraction by $C\,e^{-B_m}$, where $B_m=2|m|[\ln(M_a+\sqrt{M_a^2-1})-\sqrt{1-M_a^{-2}}]\simeq2|m|\ln(2M_a/e)$ and $M_a=|m|/(k_0a)$. The exact outgoing Hankel wave obeys $|H_m^{(1)}(k_0a)|^{-2}=p\,(\pi|m|/2)\,e^{-B_m}$ with $p=0.71$--$0.99$ ($|m|=2$--40, $M_a=2$--20), matching both the $G=1$ exponent and the $2/e$ factor of Eq.~(\ref{eq:abbeMax}). This recovers Chu's radiation-$Q$ scaling $(k_0a)^{-2|m|}$: superdirective antennas pay exponentially in signal beyond $2k_0a$~\cite{Chu1948,ToraldoDiFrancia1952,Harrington1958}. Abbe's limit, the near-field probe, the superdirective antenna, and the metamaterial lens thus form four regimes of one inequality, separated by $N$ and $G$.

\section{S10. Material data and thin-film damping}
\paragraph*{Metals and thin-film damping.} We interpolate the bulk optical constants of Johnson and Christy~\cite{JohnsonChristy1972}. At 633~nm, Au has $\epsilon=-11.75+1.26i$ ($\delta=6.1^\circ$) and Ag has $\epsilon=-18.3+0.48i$ ($\delta=1.5^\circ$, $G_{\rm mat}=76$). At 365~nm, Ag has $\epsilon=-2.58+0.25i$ ($G_{\rm mat}=21$). Gap plasmons in a gap $d$ satisfy $kd=2\,\mathrm{artanh}(-\epsilon_d/\epsilon_m)$, so $\phi\simeq\delta$ and $Q\simeq|\epsilon'|/\epsilon''$. The exact cone-on-plane check in Sec.~S7 uses a separate interpolation for Au, $\epsilon=-11.73+1.23i$, which changes $G_{\rm mat}$ by 2\%.

In a metal film of thickness $t$, surface scattering increases the damping rate to $\gamma=\gamma_{\rm bulk}+\hbar v_F/t$~\cite{Kreibig1995}. Using $\gamma_{\rm bulk}=0.021$~eV and $v_F=1.39\times10^6$~m/s for Ag, and $0.070$~eV and $1.40\times10^6$~m/s for Au, we scale $\epsilon''$ proportionally with $\gamma$. For a 5-nm silver film, this raises $\epsilon''$ by a factor of 9.7.

\paragraph*{Hexagonal boron nitride, ZnSe, SiC, and graphene.} For hBN, we adopt the room-temperature Lorentz fits of Giles \textit{et al.}~\cite{Giles2018} for hyperbolic phonon polaritons~\cite{Dai2014}. In cm$^{-1}$, the parameters $(\epsilon_\infty,\omega_{TO},\omega_{LO},\gamma)$ for the in-plane ($t$) and axial ($z$) components are $(4.9,1360,1614,7)$ and $(2.95,760,825,3)$ in natural hBN, and $(5.32,1359.8,1608.7,2.1)$ and $(3.15,755,814,1)$ in h$^{11}$BN. Thin-slab polaritons of wavenumber $q$ in thickness $d$ obey $qd=-2\zeta\arctan[1/(\epsilon_t\zeta)]$ with $\zeta=\sqrt{\epsilon_z/\epsilon_t}/i$. At 1500~cm$^{-1}$, this gives $Q=18$ for natural hBN and $Q=60$ for h$^{11}$BN, while the larger damping of Nandanwar \textit{et al.}~\cite{Nandanwar2025}, $\gamma_t=3.36$~cm$^{-1}$, yields $Q=38$.

At 1500~cm$^{-1}$, the in-plane permittivities are $\epsilon_t=-4.48+0.077i$ for h$^{11}$BN, $-4.48+0.123i$ under Nandanwar damping, and $-4.34+0.242i$ for natural hBN. These correspond to $\delta_t=0.98^\circ$, $1.57^\circ$, and $3.20^\circ$, and $G_{\rm mat}=116$, 73, and 36. The axial permittivity of h$^{11}$BN is $\epsilon_z=2.98+1.5\times10^{-4}i$, which satisfies ${\rm Im}(e^{-i\tau}\epsilon_z)<0$ as Theorem~2$'$ requires. Across the upper reststrahlen band, $G_{\rm mat}$ of h$^{11}$BN takes the values 64, 109, 116, and 85 at 1400, 1450, 1500, and 1550~cm$^{-1}$.

For the dielectric spacer, ZnSe has $n=2.41$ ($\epsilon_d=5.8$) at 6.7~$\mu$m and remains transparent from 0.6 to 20~$\mu$m. For SiC, the Lorentz parameters $(6.56,797,970)$~cm$^{-1}$ with $\gamma=4.76$~cm$^{-1}$ give $\epsilon=-4.91+0.28i$, $\delta=3.3^\circ$, and $G_{\rm mat}=35$ at 900~cm$^{-1}$. For graphene, room-temperature experiments measure $Q\approx25$ ($G_{\rm wave}=12.5$) in hBN-encapsulated graphene~\cite{Woessner2015} and $Q\approx13$ for acoustic plasmons over a metal, independent of spacer thickness~\cite{Menabde2021}.

\paragraph*{Material selection rule.} In a polar crystal, $\epsilon=\epsilon_\infty(\omega_{LO}^2-\omega^2-i\gamma\omega)/(\omega_{TO}^2-\omega^2-i\gamma\omega)$. To leading order in $\gamma$, the ratio $|\epsilon'|/\epsilon''$ inside the reststrahlen band equals $(\omega^2-\omega_{TO}^2)(\omega_{LO}^2-\omega^2)/[(\omega_{LO}^2-\omega_{TO}^2)\gamma\omega]$. Maximizing at $\omega_*^2\simeq(\omega_{TO}^2+\omega_{LO}^2)/2$, where $\epsilon'\simeq-\epsilon_\infty$, gives
\begin{equation}
G_{\rm mat}^{\max}\simeq\frac{\omega_{LO}^2-\omega_{TO}^2}{2\gamma\,\omega_*}\simeq\frac{\omega_{LO}-\omega_{TO}}{\gamma} ,
\label{eq:rule}
\end{equation}
which is simply the reststrahlen bandwidth divided by the phonon linewidth. Exact band maxima match this rule closely: 36.2 versus 36.2 for natural hBN, 118.3 versus 118.1 for h$^{11}$BN, 74.0 versus 73.8 under Nandanwar damping, and 36.3 versus 36.2 for SiC. The three bands of $\alpha$-MoO$_3$ peak at 32, 25, and 34, within 6\% of the rule (\texttt{c29\_reststrahlen\_rule.py}).

Because the peak occurs near $\epsilon'\simeq-\epsilon_\infty$ ($1.05$--$1.1\,\epsilon_\infty$ in practice), the ideal dielectric partner has $\epsilon_d\simeq\epsilon_\infty$, or slightly above it for a far-field hyperlens. Pairing h$^{11}$BN ($\epsilon_\infty=5.32$) with ZnSe ($\epsilon_d=5.8$) retains 99.9\% of $G_{\rm mat}$ at the band peak and 99.2\% at 1500~cm$^{-1}$ ($\eta=1.29$). For a Drude metal, $G_{\rm mat}\simeq(2\omega/\gamma)\,|\epsilon'|/(|\epsilon'|+\epsilon_\infty)$ to within 0.4\%, governed by the number of optical cycles per relaxation time $1/\gamma$~\cite{West2010}. Overall, this rule favors strongly polar crystals of light atoms with wide bands and narrow phonon lines, achieved through isotopic purification and crystalline perfection~\cite{Arbabi2011}.

\section{S11. Detailed designs}
\paragraph*{Metal laminates.} Section~S3A shows that concentric laminates saturate $G_{\rm mat}$ quasi-statically, yet radiate to the far field only when $\epsilon_d>|\epsilon_m'|$. Two additional effects limit metallic stacks: thin-film surface scattering lowers 5-nm silver from $G_{\rm mat}=76$ to about 8 (Sec.~S10), and finite-period Bloch decay grows once $m\Lambda/r$ is no longer small. Full-wave transfer matrices (Sec.~S3A) show that visible metal laminates with transparent dielectrics lose all channels, whereas near-ultraviolet silver stacks keep about 20 channels. We therefore do not quote visible-light metal laminate resolutions.

\paragraph*{h$^{11}$BN--ZnSe laminate.} The designed hyperlens consists of 190 concentric cylindrical layers of h$^{11}$BN and ZnSe of equal thickness, with a radially scaled period $\Lambda=\rho/20$. The optic axis of h$^{11}$BN points along the cylinder axis so that the in-plane TM field sees only $\epsilon_t$. At $\lambda_0=6.67~\mu$m, the period scales from 10~nm (5-nm rings) at $r_{\rm in}=0.2~\mu$m to 1~$\mu$m at $r_{\rm out}=20.6~\mu$m ($M\approx100$). Into ZnSe at the outer surface, orders $|m|\le k_0nr_{\rm out}=46.8$ propagate. We solved the exact 2D TM transfer of each channel into an outgoing Hankel wave using Bessel-function layer matrices in 60-digit arithmetic (\texttt{fullwave/hbn\_power.py}, \texttt{hbn\_laminate.py}).

\noindent\emph{Power efficiency and input normalization.} To quantify internal loss under an equal-admitted-power source model, we compute the admitted-power ratio $T_m=P_{\rm out}/P_{\rm in}$, where $P=r\,{\rm Im}(H_z^*\epsilon^{-1}\partial_rH_z)$ is the net outward active power per unit length. This normalization differs from Sec.~S5, which normalizes to an incident mode in a uniform input lead (or fixed boundary trace in Theorem~5); here $P_{\rm out}/P_{\rm in}$ divides by the active power already admitted into the first layer.

In a uniform lossless cylinder, the Bessel Wronskian keeps $P_{\rm out}/P_{\rm in}=1$ even across the evanescent zone, omitting the reactive source-coupling cost that produces the free-space $M^{-2|m|}$ scaling. Inside the lossy hyperbolic laminate, channels propagate down to $r_{\rm in}$ and $P_{\rm out}/P_{\rm in}$ tracks bulk absorption. A normalization-independent full-wave check of Theorem~2$''$ acts directly on the twisted-flux ratio $\F_{\rm out}/\F_{\rm in}$ (\texttt{c15\_maxwell\_bound.py}, Sec.~S3A).

\begin{figure}[ht]
\includegraphics[width=0.62\textwidth]{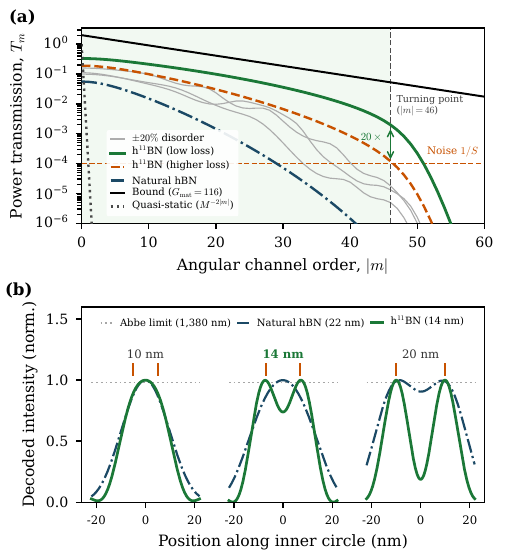}
\caption{\textbf{Full-wave mid-infrared h$^{11}$BN--ZnSe hyperlens ($\bm{\lambda_0=6.67~\mu\text{m}}$, $\bm{M\approx 100}$).} (a) Internal radial power ratio $T_m=P_{\rm out}/P_{\rm in}$ into ZnSe (normalized to net admitted power at $r_{\rm in}$) across $190$ layers for h$^{11}$BN with phonon damping of Giles \textit{et al.}~\cite{Giles2018} (solid; $T_{46}=20/S$ at the propagation cutoff $|m|=46$) or Nandanwar \textit{et al.}~\cite{Nandanwar2025} (dashed; $T_{46}=1.2/S$), natural hBN (dash-dotted), and three $\pm 20\%$ thickness-disorder realizations (grey), plotted for reference alongside the fixed-lead bound $2M^{-2|m|/G_{\rm mat}}$ ($C=2$, $G_{\rm mat}=116$, black) and free-space fixed-source quasi-static decay $M^{-2|m|}$ (dotted; see Sec.~S11 text on input normalization). (b) Wiener reconstructions in ZnSe ($S=10^4$, equal admitted power per channel, averaged over $200$ phase-resolved realizations) of pairs of line sources $10$, $14$ and $20~\text{nm}$ apart on $r_{\rm in}$, versus natural hBN (same pairs; $22$-nm limit) and Abbe's limit in ZnSe ($1.38~\mu$m, dotted).}
\label{fig:hbnlens}
\end{figure}

\noindent\emph{Channel count and information.} Because the wave impedance changes from input to output, the field ratio $|t_m|^2=|H_z(r_{\rm out})/H_z(r_{\rm in})|^2$ differs from $T_m$; at $m=46$, $T_m=1.97\times10^{-3}$ versus $|t_m|^2=5.2\times10^{-3}$. For decoding we rescale $t_m$ so $|t_m|^2=T_m$ while keeping its exact phase. Every channel up to $|m|=46$ arrives at least $19.7\times$ above the $S=10^4$ noise floor [Fig.~\ref{fig:hbnlens}(a)], and $1.2\times$ above it under the larger damping of Nandanwar \textit{et al.}

Here $|m|=46$ is the ZnSe turning point ($k_0nr_{\rm out}=46.8$). Higher orders still tunnel out ($T_m\ge1/S$ up to $|m|=50$, or 101 channels), so counting only to $|m|=46$ is conservative. Halving the period to $\Lambda=\rho/40$ raises the effective $G$ toward 80 (Sec.~S9). Table~\ref{tab:laminate} lists all variants at $S=10^4$, counting channels up to the first one below $1/S$ or $|m|=46$, with $I=\sum_m\log_2(1+ST_m)$ over counted channels (for natural hBN, summing all $|m|\le46$ yields 331 bits including sub-threshold channels).
\begin{table}[ht]
\singlespacing
\caption{Full-wave hBN laminate, $M\approx100$, $r_{\rm in}=0.2~\mu$m.}
\label{tab:laminate}
\footnotesize
\begin{ruledtabular}
\begin{tabular}{lcccc}
case & channels & $\Delta x=\pi r_{\rm in}/m_{\max}$ & ${\rm NA}_{\rm eff}$ & bits per shot\\ \hline
h$^{11}$BN, $\gamma_t=2.1$~cm$^{-1}$ & 93 & 13.7~nm ($\lambda_0/490$) & 244 & 850\\
h$^{11}$BN, $\gamma_t=3.36$~cm$^{-1}$ & 93 & 13.7~nm & 244 & 660\\
natural hBN, $\gamma_t=7$~cm$^{-1}$ & 59 & 21.7~nm ($\lambda_0/310$) & 154 & 331\\
h$^{11}$BN, $\pm10\%$ random layer errors (3 realizations) & 93--95 & 13.4--13.7~nm & 244--249 & 700--745\\
h$^{11}$BN, $\pm20\%$ random layer errors (3 realizations) & 65--81 & 15.7--19.6~nm & 170--212 & 470--575\\
\end{tabular}
\end{ruledtabular}
\end{table}

\paragraph*{Decoding.} The detected far field obeys $b_m=t_ma_m+z_m$ for $|m|\le46$, where $|a_m|^2$ is the admitted power per channel and $z_m$ is complex Gaussian noise of variance $\langle|a_m|^2\rangle/S$. A source that instead imposes equal field amplitudes on the inner circle weights channels differently and requires separate normalization. With $|t_m|^2=T_m$, the Wiener filter $\hat a_m=t_m^*b_m/(|t_m|^2+1/S)$ reconstructs $\sum_m\hat a_me^{im\varphi}$.

We decoded three pairs of mutually incoherent line sources by averaging 200 random relative phases. With h$^{11}$BN, the midpoint-to-peak intensity ratio [Fig.~\ref{fig:hbnlens}(b)] is 1.00, 0.74, and 0.19 for separations of 10, 14, and 20~nm. Natural hBN (22-nm limit) resolves none of the pairs, showing only a shallow dip at 20~nm (\texttt{make\_fig4\_hbn.py}). Abbe's limit in ZnSe ($\lambda_0/2n=1.38~\mu$m) transmits only $m=0$, producing a flat profile for every pair.

\paragraph*{Assumptions and caveats.} Like the cylindrical hyperlens of Liu \textit{et al.}~\cite{Liu2007}, this lens is two-dimensional: objects are axial line sources and only angular detail is magnified. Objects must also sit within a few nanometers of the inner surface. Across a standoff $d$, channel $m$ decays as $e^{-md/r_{\rm in}}$, falling to $1/e$ at $m=46$ for $d=4.3$~nm. In power, $e^{-2|m|d/r_{\rm in}}$ consumes the $m=46$ margin (19.7 nominal, or 1.19 at larger damping) by $d\simeq6.5$~nm and $0.4$~nm, so the 14-nm prediction applies to sources on or within a few nanometers of $r_{\rm in}$.

Figure~\ref{fig:hbnlens}(b) averages decoded intensity over incoherent source phases while assuming phase-resolved detection of each snapshot. Two in-phase coherent sources resolve at roughly 20~nm instead. Because per-channel output SNR exceeds 20, the reconstruction closely tracks the ideal $|m|\le46$ band-limited image, and $\Delta x=\pi r_{\rm in}/m_{\max}$ gives the Abbe/Rayleigh incoherent resolution. Layer thickness errors shift the phases of $t_m$ by 0.35~rad rms at $\pm10\%$ and 1.0~rad at $\pm20\%$, requiring calibration of each device. The 95 channels in one $\pm10\%$ sample stem from its slightly larger outer radius, and three realizations per level are illustrative.

Finally, the design exits into semi-infinite ZnSe, corresponding in practice to a ZnSe solid-immersion lens; exiting directly into air limits propagation to $|m|\le19$ (about 33~nm). Since $\eta=\epsilon_d/|\epsilon_t'|>1$ holds above roughly $1485$~cm$^{-1}$ and $G_{\rm mat}$ drops to 85 at 1550~cm$^{-1}$, the usable band spans about 1485--1560~cm$^{-1}$. Fabrication requires an axial optic axis, such as annuli cut from a crystal tens of micrometers thick, and assumes bulk phonon damping persists in 5-nm rings. Rolled or conformally grown hBN has a radial optic axis and falls under Theorem~7 rather than Theorem~2$'$.

\paragraph*{Thickness-tapered h$^{11}$BN.} When the film thickness grows in proportion to radius, the slab polariton acts as a single scale-invariant guided wave with $Q=60$ and $G_{\rm wave}=30$. Using one optimized $\kappa$ at $\lambda_0=6.67~\mu$m and $S=10^4$, an $M=100$ taper (4.6-nm apex, $1^\circ$ taper angle, $r_{\rm in}\approx0.25~\mu$m, $r_{\rm out}\approx25~\mu$m) carries 43 channels ($m_{\max}=21$) and 290 bits, 19 times the 15 bits of free space. This yields $\Delta x=\pi r_{\rm in}/m_{\max}=38$~nm ($\lambda_0/175$, ${\rm NA}_{\rm eff}\approx88$). Increasing magnification to $M=200$ (2.3-nm apex, $r_{\rm in}\approx0.13~\mu$m) keeps 39 channels ($m_{\max}=19$) and reaches $\Delta x\approx21$~nm ($\lambda_0/320$, ${\rm NA}_{\rm eff}\approx160$).

\paragraph*{Retardation.} The scale-invariant model uses $qd=$ const, which holds to 0.5\% for $q\ge10k_0$ across the inner half of $\ln M$. Solving the full retarded slab dispersion along the $M=100$ taper keeps 45 channels instead of 43, because the retarded wave becomes slightly less lossy near the outer rim (\texttt{fullwave/hbn\_retarded.py}). These estimates assume $Q$ persists down to a few-nanometer thickness; under the larger damping of Nandanwar \textit{et al.}~\cite{Nandanwar2025}, 29 channels remain at $M=100$.

\section{S12. Numerical simulations and supporting code}
All scripts are provided in \texttt{supporting\_code.zip}, in its \texttt{calc/} folder, together with their computed results and a README that maps each script to the section and figure it supports. Table~\ref{tab:checks} summarizes the main numerical simulations; the numerical simulations testing Theorems 4--7 (\texttt{c18}, \texttt{c20}, \texttt{c23}--\texttt{c28}, \texttt{c30}, \texttt{c31}) are described in Sec.~S3. The archive also contains the scripts that generate every figure of the main text (\texttt{calc/make\_fig1.py}, \texttt{calc/make\_figs2\_3.py}) and of this Supplement (\texttt{calc/make\_figS2\_maxwell.py}, \texttt{calc/make\_figS7\_hbn\_lens.py}, and companion scripts).

\begin{table}[htp]
\singlespacing
\renewcommand{\arraystretch}{1.08}
\caption{Summary of numerical simulations.}
\label{tab:checks}
\footnotesize
\begin{ruledtabular}
\begin{tabular}{>{\raggedright\arraybackslash}p{0.44\textwidth}>{\raggedright\arraybackslash}p{0.21\textwidth}>{\raggedright\arraybackslash}p{0.27\textwidth}}
simulation & result & script\\ \hline
Twisted flux along 300 random non-periodic profiles ($\kappa,p$ piecewise linear, $m=1$--5, $\phi=1^\circ$--$40^\circ$) & never increases; $T\le0.55\times$ bound & \texttt{c7\_twisted\_flux.py}\\
Random graded media at $Q=10$, $m=3$ (40 profiles), and 1500 random finite sections at all loss angles & all obey the bound; optimum reaches it to 1\% & \texttt{c8\_universal.py}\\
Inward propagation (nanofocusing), 300 random profiles & $T\le0.50\times$ bound & (in text)\\
Periodic profiles: Bloch identities (150 cells); 20\,000 cells with $p$ over three decades & residuals $<7\times10^{-4}$; min ratio 1.0000003 & \texttt{c5}, \texttt{c6}\\
Material limit: 20\,000 random metal--dielectric multilayers (Ag, Au) & min ratio 1.00002 & \texttt{c9\_material\_bound.py}\\
Concentric laminate optimum versus $\sin(\delta/2)$, $\delta=0.5^\circ$--$30^\circ$ & equal to $10^{-15}$ & \texttt{c10\_material\_fig.py}\\
Mercator form of the adiabatic lens versus direct integration & $2\times10^{-9}$ & \texttt{c1\_exact\_and\_bound.py}\\
Full-wave (Bessel) simulation of metal laminates & visible: no channel; 365 nm: $\sim$20 channels & \texttt{fullwave/fw\_laminate.py}\\
Retarded slab dispersion along the h$^{11}$BN taper & 45 channels (vs 43 scale-invariant) & \texttt{fullwave/hbn\_retarded.py}\\
Uniaxial theorem, 36 random and designed $(\rho,z)$ structures with h$^{11}$BN & identity to $10^{-10}$; never violated & \texttt{c13\_uniaxial\_film.py}\\
Flat stacks with retardation, $1.2\times10^5$ random stacks and targeted search & above Theorem 2$''$ (min ratio 1.02) & \texttt{c14\_planar\_retarded.py}, \texttt{c14b\_planar\_tight.py}\\
Maxwell bound (TM and TE), 180 random cylindrical and spherical stacks & never violated; TE tight to 0.5\% & \texttt{c15\_maxwell\_bound.py}\\
Full-wave h$^{11}$BN--ZnSe laminate, all channels, damping and disorder variants & 93 channels, 13.7~nm & \texttt{fullwave/hbn\_channels.py}, \texttt{hbn\_power.py}\\
Any microstructure, effective medium: $1.6\times10^5$ hierarchical laminates (ranks 1--3, any angles, 2--3 materials) & $G/(G_{\rm mat}K)\le0.9999$ & \texttt{c16}, \texttt{c16b}\\
Spiral-laminate optimum versus $G^*$, $10^5$ random $(|\epsilon_m|/\epsilon_d,\delta)$ & equal to $10^{-15}$ & \texttt{c19\_spiral\_exact.py}\\
Any microstructure, exact Bloch waves: 6000 random pixelated cells; pixelated spirals & min ratio 1.12; spirals $\to G^*$ (0.99 at $128^2$) & \texttt{c17}, \texttt{c19}\\
Any microstructure with retardation: 3000 random flat TM cells, $\xi=1.2$--8 & never violated (min ratio 3.3) & \texttt{c21\_tm\_retarded\_micro.py}\\
Material selection rule, Eq.~(\ref{eq:rule}), seven reststrahlen bands and two Drude metals & within 1\% (6\% for $\alpha$-MoO$_3$ $x$) & \texttt{c29\_reststrahlen\_rule.py}\\
Anisotropic crystals (Theorem 7): lemma ($3\times10^5$ tensors), $2\times10^5$ spiral crystals, $2\times10^4$ layered and 64 dilation-invariant structures & never violated; spirals attain it (1.0000) & \texttt{c30\_anisotropic.py}\\
hBN and $\alpha$-MoO$_3$ with optic axes in the plane & $G_{\rm cr}=237$ (h$^{11}$BN, 1500~cm$^{-1}$), 48 ($\alpha$-MoO$_3$) & \texttt{c31\_crystals\_inplane.py}\\
Free space as $G=1$: vacuum standoff law; small-source radiation, $|m|=2$--40, $M=2$--20 & standoff exact; source attains the $G=1$ exponent ($p=0.71$--$0.99$) & \texttt{c32\_free\_space.py}\\
\end{tabular}
\end{ruledtabular}
\end{table}

\clearpage
\renewcommand{\bibsection}{\section*{References}}
\singlespacing
\small
\bibliography{refs}